\documentclass[10pt]{article}

\usepackage[margin=1.8cm]{geometry}
\usepackage[T1]{fontenc}
\usepackage[utf8]{inputenc}
\usepackage{lmodern}
\usepackage{amsmath}
\usepackage{amssymb}
\usepackage{graphicx}
\usepackage{float}
\usepackage{booktabs}
\usepackage{longtable}
\usepackage{array}
\usepackage{calc}
\usepackage{caption}
\usepackage[authoryear,round]{natbib}
\usepackage[colorlinks=true,allcolors=blue]{hyperref}
\usepackage{parskip}

\setkeys{Gin}{keepaspectratio}

\graphicspath{{figures/}}

\newcommand{\figref}[1]{Figure~\ref{#1}}
\newcommand{\tblref}[1]{Table~\ref{#1}}

\providecommand{\tightlist}{%
  \setlength{\itemsep}{0pt}\setlength{\parskip}{0pt}}

\title{\textbf{Earning and Learning in Marketing Mix Models}\\[0.4em]
  \large How budget decisions shape what your model can learn,\\
  \large and what a small exploration budget buys}

\author{%
  Juan Camilo Orduz\\\textit{PyMC Labs}
  \and
  Rocco De Rosa\\\textit{PyMC Labs}%
}

\date{August 2026}

\begin{document}
\maketitle

\begin{abstract}
Marketing mix models (MMMs) are usually run in a loop: we fit the model on past spend and revenue, an optimizer turns
its saturation curves into a budget split, we spend that split, and we re-fit the model as new data arrive. We
simulate this loop in a six-channel synthetic market with known true curves, re-fitting a Bayesian MMM every week for
a year, and find that it does not learn on its own. When the budget follows the recommendation exactly (the greedy
policy), each channel stays at one point on its curve, spend stops varying, and the uncertainty about where each
channel saturates stops shrinking. We compare eight budget policies, among them random shifts, directed exploration
aimed at posterior disagreement, Thompson sampling, and optimistic upper confidence bound (UCB) exploration, and run
each policy \(20\) times in three markets: a stationary market, one where the model starts out wrong about a channel,
and one that shifts mid-year. In the stationary market, moving \(10\%\) or \(25\%\) of the weekly budget about one week in
ten is cheap: directed exploration gives up \(1.2\%\) of annual revenue against greedy's \(0.8\%\) and eliminates \(52\%\)
of the starting uncertainty against greedy's \(30\%\). Where the moves land matters more than how many we make. When the
model is wrong about an under-funded channel, greedy never collects the data that would correct it and gives up about
\(34\%\) of achievable revenue, while directed exploration gives up \(4.0\%\) and recovers about \$14.9 million a year for
a \$50 million advertiser. A sweep over boundary conditions shows that exploration pays only where greedy is blind and
the loop keeps re-fitting. The practical rule is to keep a little aimed exploration on at all times, matched to how
fast the market moves.
\end{abstract}

A marketing mix model (MMM) estimates how much each marketing channel, such as TV, search or social media, contributes
to a business outcome like weekly revenue. It describes the outcome as a baseline for trend and seasonality plus one
contribution per channel, and each contribution reflects two effects: carryover, because an ad keeps working for some
weeks after it runs, and saturation, because each extra dollar in a channel brings less revenue than the one before.
Teams fit the model on a few years of weekly spend and revenue, read off the return of each channel, and use those
estimates to decide how to split the next budget.

These estimates are hard to pin down, however. Historical spend is set by planners rather than assigned at random,
channels tend to move together, and the spend on each channel rarely strays far from its usual level, so the data often
cannot show where each curve bends. A Bayesian MMM reports this difficulty as wide uncertainty about the curves, and
this paper asks whether the routine use of the model collects the data that would narrow it.

In practice, most teams run an MMM in a loop: the model reads the history of spend and revenue, an optimizer turns its
estimates into a recommended budget split, the team spends that split, and next quarter the model is re-fit with the new
data. We ran this loop in a controlled simulation to see how much it learns on its own. When the budget follows the
recommendation exactly, spend stops varying, and data without variation add little new information, so revenue stays
strong while the model's estimates stop improving.

This stall is a property of the loop, and it does not argue against the model or the team that runs it. Instead, it
argues for treating the MMM as one part of a learning process: with a small amount of deliberate spend variation, the
same model keeps improving quarter after quarter. In this paper we show the mechanism, what the variation costs, and how
little of it is needed. We also show that when the model starts out wrong about a channel, the same small variation is
how the loop finds revenue that the recommendation alone never finds.

We study the tension between earning and learning. The budget split that earns the most this week is also the split that
teaches the model the least, because the most profitable spend level for a strong channel sits on the flat part of its
curve, where each new week of data looks like the last. The weeks that would teach the model something sit near the bend
of the curve instead.

We therefore ask how often, and where, we should move a small slice of the budget so that the model's estimates improve
as fast as possible while the revenue given up stays small. The moves are small by design: about one week in ten, we
shift a fixed slice of the weekly budget (here \(10\%\) or \(25\%\) of it) from one channel to another, keeping the total
unchanged and every channel within its guardrails.

This work builds on two lines of research. The first is marketing mix modeling, where Bayesian MMMs with carryover and
saturation are standard \citep{jin2017} and the limits of what a passively collected spend history can identify are
well documented \citep{chanperry2017,lewis2015}. The second is sequential decision making: \citet{agdur2023}
formulates MMM budget allocation as a sequential decision problem and names low variance in spend as one of its failure
modes.

Within this second line, bandit formulations of multichannel budget allocation with saturating response curves
\citep{nuara2018,gangopadhyay2025}, bandit experiments in display advertising \citep{schwartz2017}, and
adaptive experiments for policy choice \citep{kasy2021} study the same tension between earning and learning from
the online-learning side. Our paper sits between these two lines of work. The model is an ordinary MMM, re-fit the way a
team would re-fit it, and the question is which budget policy to run around it.

Real response curves also move as creative wears out, auctions shift, and competitors react, and a loop whose spend
never varies cannot detect such drift, let alone track it. Most of this paper nevertheless uses a static market, which
is the conservative case for our argument. The exception is the \emph{A Market Shock} section, where the truth jumps
mid-year, and we return to drift in the \emph{Limitations} section.

The rest of the paper is organized as follows. We first explain what an MMM estimates and why steady spend adds no new
information about the saturation curves behind a budget recommendation (\emph{What an MMM Estimates}). We then measure how
uncertain the curves remain after two years of data and what that uncertainty costs (\emph{Two Years of Data}), and show how
a loop that always follows the recommendation stops learning (\emph{The Greedy Loop}).

Next, we compare eight budget policies on how fast each one reduces the model's uncertainty and what that costs in
revenue (\emph{Exploration Policies}). We then study a market where the model starts out wrong about a channel and a market
that shifts mid-year (\emph{A Misjudged Channel}), and map where exploration wins and where it does not (\emph{Boundary
Conditions}). The \emph{Conclusion} collects the key findings, the limitations, the assumptions of the simulation, and a
guide to which policy fits which situation, and the appendices give the details of the mechanism, the comparison with
Thompson sampling and UCB, and the reuse of the exploration log. All the code and data needed to reproduce the results
are available at \url{https://github.com/pymc-labs/mmm-loop}, as the \emph{Reproducibility} section describes.

\section{What an MMM Estimates}\label{what-an-mmm-estimates}

\begin{figure}[H]
\centering
\includegraphics[width=0.6\textwidth]{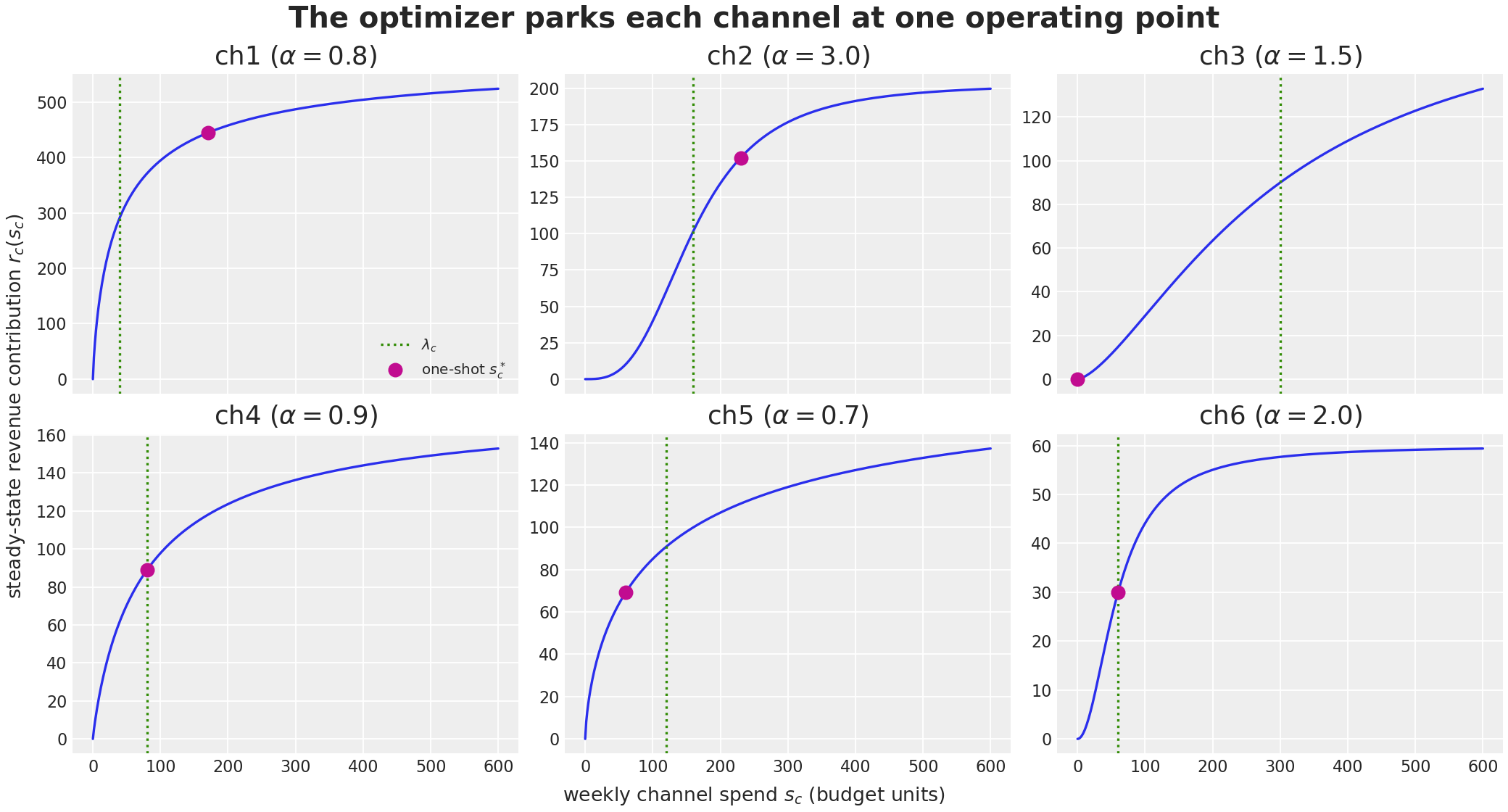}
\caption{Saturation curves for the six simulated channels. The dot on each curve is the spend level the optimizer picks for
that channel.}\label{fig-saturation}
\end{figure}

A budget recommendation rests on a set of saturation curves, one per channel, and each curve answers one question: if we
put this much money into the channel in a week, how much revenue comes back? The curves bend because channels saturate:
the first dollars bring the most revenue, and beyond some level each extra dollar brings less. The optimizer reads these
curves and places the budget where the next dollar still brings revenue. \figref{fig-saturation} shows the curves for the six
channels of the simulated market that we use throughout this paper.

The dot on each curve in \figref{fig-saturation} is the optimizer's chosen spend level, and once the budget is set, the channel
stays at that one point on its curve, week after week. A single point, however, does not determine a curve. To learn the
shape of a curve, the model needs to see the channel at different spend levels, so steady spend adds almost no new
information. \figref{fig-curve-probe} in the \emph{Appendix: Learning on the Saturation Curve} section draws this idea: a
well-observed operating point, and two probes that rule out most of the plausible curves.

We can think of each week of spend as a small experiment. Spending the same amount as always repeats an experiment the
team has already run many times, so one more run teaches the model almost nothing. The informative weeks instead spend
differently from the plan, at the levels where the model's plausible curves still disagree about the outcome. The
optimizer on its own therefore never orders the weeks that would improve the model the most, a point that the \emph{Appendix:
Information Score} section makes precise and maps in a figure.

\section{Two Years of Data}\label{two-years-of-data}

Our simulation uses a synthetic market with six channels whose true curves we know, so we can compare every estimate
with the truth. We generated two years of weekly data with realistic carryover, seasonality, and noise, and fit them
with the open-source \href{https://www.pymc-marketing.io/}{PyMC-Marketing} package, the same model a real team would use. The
companion notebook \texttt{adaptive\_budget\_simulation.ipynb} overlays the estimated curves on the true ones: the model recovers
the overall shape, but the uncertainty bands stay wide.

How wide the bands stay depends on where each channel sits on its own curve: relative to its true value, the uncertainty
about the saturation point is roughly five times larger on the least certain channel than on the most certain one. Every
channel here receives a similar budget, so this pattern comes from where the spend lands on the curve. A channel that
sits far out on the flat part of its curve delivers almost the same contribution every week, so its effect is hard to
separate from the noise and the data cannot locate where its curve bends. In contrast, a channel that spends on the
curving part is measured much more precisely from the same amount of data. This is the central mechanism of the loop:
the precision of an estimate depends on where the spend sits on the curve.

This uncertainty has a cost. When we gave the fitted model to the budget optimizer, its allocation captured \(94.5\%\) of
the revenue that an all-knowing allocation would earn, and the missing \(5.5\%\) is the cost of asking for a precise
answer from curves that the data do not pin down. We call that all-knowing benchmark the \textbf{oracle}: the best \emph{constant}
weekly split we could hold all year if we knew the true curves. The \textbf{regret} of a policy is the revenue it gives up
against the oracle, as a percentage of the oracle's revenue, so lower is better. Every ``revenue given up'' figure and
every ``regret'' column in this paper is this quantity, and it is the cost we attach to exploring.

\textbf{Remark:} Carryover lets a one-week reallocation briefly benefit from the tail of a slower-decaying channel, so a
policy can beat the steady-state oracle in an isolated week. Over the full year the oracle wins in every run, so the
annual regret numbers are unaffected, but the weekly regret can be negative.

\section{The Greedy Loop}\label{the-greedy-loop}

Having measured how uncertain the curves are after two years, we next ran the full loop for a simulated year. Every week
we re-fit the model on all data so far, the optimizer sets next week's budget, and the market responds. We call this
policy \textbf{greedy} because it always puts the money where the model currently sees the highest return.

If the loop improved itself, its uncertainty would shrink steadily, but it does not. On the flagship channel (channel
1), the uncertainty under the greedy loop falls for a couple of months and then stays flat, because every week looks
like the last. A budget that rotates on purpose ends the year with about \(35\%\) less uncertainty from the same number of
weekly observations. Both loops see the same amount of data, so the difference comes from the variety in it.

On the channel that greedy leaves unfunded, the uncertainty does not shrink at all. The companion notebook shows both
trajectories and how the greedy spend stops changing, and the greedy curve in \figref{fig-policies} shows the failure most
clearly: it stays flat, far above every policy that keeps varying its spend.

\section{Exploration Policies}\label{exploration-policies}

If steady budgets are the problem, the fix is to vary spend on purpose. Alongside greedy, we compare seven policies that
do this, labeled as in \figref{fig-policies}. Five of the seven share one design, so that each comparison isolates a single
difference: every week, each of the five re-fits the model, asks the optimizer for the recommended split, and flips a
biased coin. In most weeks it spends the recommended split, and about one week in ten it moves one small slice of the
budget from one channel to another and keeps the total unchanged.

All five use the same menu of moves: any pair of channels, and a slice of either \(10\%\) or \(25\%\) of the weekly budget,
provided both channels stay inside their guardrails. We call these five policies \textbf{capped}, because they only move this
small fixed slice. Four of them differ only in \emph{which} move they pick from the menu, because each one scores the
candidate moves with a different question. The fifth, annealed directed, keeps the question of directed exploration and
changes only how often the coin comes up heads.

Two policies do not share this design: constant rotation ignores the recommendation, and aggressive Thompson re-plans
the whole budget every week. The eight policies are:

\begin{itemize}
\tightlist
\item
  \textbf{Greedy} (no exploration): never flips the coin, so it spends the recommended split every week, all year. It is the
  baseline for all other policies.
\item
  \textbf{Random shifts} (``eps-greedy \(0.10\)'', unaimed): picks a move from the menu at random, so the donor channel, the
  recipient channel, and the slice size are all left to chance. It therefore varies the data without choosing what to
  learn about. We also call it the random explorer.
\item
  \textbf{Directed exploration} (``directed \(0.10\)'', aimed at learning): scores each candidate move by how much the model's
  plausible curves \emph{disagree} about the revenue of that move, relative to the weekly noise, and takes the move with the
  most disagreement. Because new data can resolve disagreement, this is the move that teaches the model the most, and
  computing it needs only the posterior of the fitted model. Its closest bandit relative is information-directed
  sampling \citep{russovanroy2018}, which trades this kind of information measure against expected regret.
\item
  \textbf{Annealed directed} (``annealed directed''): uses the same aim and the same menu as directed exploration, and changes
  only the coin. The exploration rate starts at about one week in seven and falls along a straight line to a permanent
  floor of one week in fifty, which averages about one week in twelve over the year. The schedule follows the calendar,
  so the rate falls week by week whether or not the estimates have improved, and it does not respond to the model's
  confidence. The step size, in contrast, is not annealed: both slice sizes stay on the menu, and the policy chooses
  between them every explore week with the same score as directed. In practice it takes the larger \(25\%\) slice in
  \(94\%\) of them.
\item
  \textbf{Thompson sampling, matched} (``thompson matched'', aimed at revenue): draws one complete set of saturation curves
  from the posterior and picks the move from the menu that would earn the most revenue \emph{if that draw were the truth}
  \citep{thompson1933,russo2018}. It uses the same coin and the same menu as directed, so the only difference is the
  aim: revenue instead of learning.
\item
  \textbf{Optimistic exploration} (``ucb matched'', aimed at revenue through optimism): the other textbook bandit rule
  \citep{lai1985,auer2002,lattimore2020}. It scores each candidate move by its \emph{optimistic}
  revenue, the mean prediction of the model plus one and a half standard deviations, so a channel becomes attractive
  either because it looks strong or because the model is unsure enough about it that it might be strong. Like matched
  Thompson, it uses the same coin and the same menu as directed.
\item
  \textbf{Thompson sampling, aggressive} (``thompson aggressive'', uncapped): the one model-guided policy outside the shared
  design. It never flips the coin and never uses the menu, and instead draws one set of curves every week and re-solves
  the \emph{entire budget} as if that draw were the truth. Keep this in mind for the rest of the paper: it moves the whole
  budget every week while the others move one small slice about one week in ten, so its results mix how well it aims
  with how much freedom it has to move.
\item
  \textbf{Constant rotation} (``spread'', the measurement ceiling): ignores the optimizer and rotates spend across channels on
  a fixed schedule. It shows how fast the model could learn if revenue did not matter, and no team should run it.
\end{itemize}

The logs show that the policies do not use the same slice size. Directed and annealed exploration take the larger \(25\%\)
slice on \(97\%\) and \(94\%\) of their explore weeks, because a larger move puts the recipient channel at a spend level the
model has not seen. The two revenue-aimed rules do the opposite: matched Thompson takes the large slice on \(4\%\) of its
moves and optimistic UCB on none, always choosing the smaller \(10\%\) step. A rule aimed at revenue prefers the least
disruptive move, which is also the least informative one, while the random explorer chooses blindly and splits between
the two sizes.

\subsection{Uncertainty by Policy}\label{uncertainty-by-policy}

\begin{figure}[H]
\centering
\includegraphics[width=0.74\textwidth]{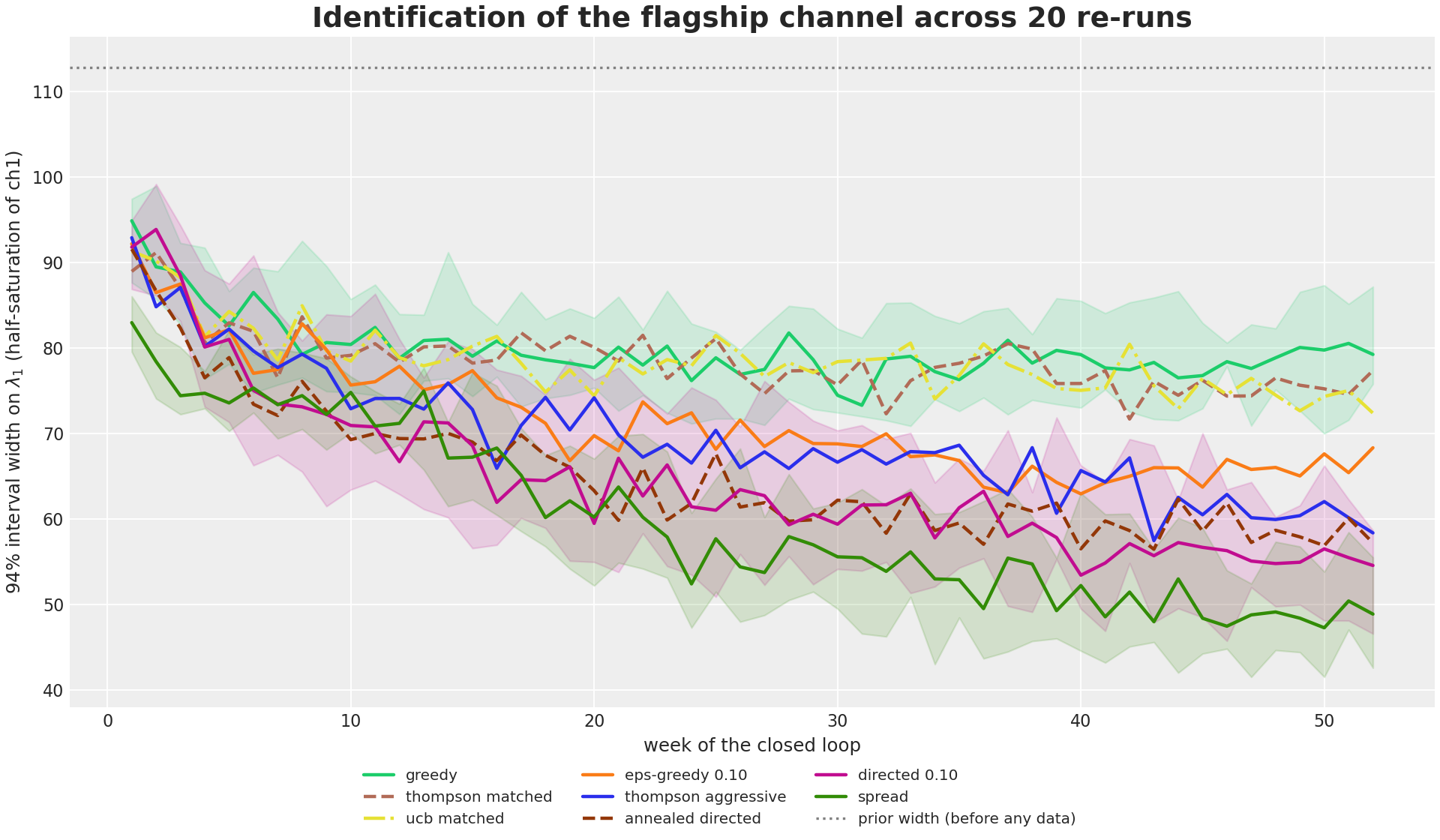}
\caption{Uncertainty about the half-saturation point of the flagship channel, week by week. Lines show the median across \(20\)
re-runs of the simulated year, and shaded bands cover the middle half of the runs for greedy, directed, and the rotation
reference. Matched Thompson and annealed directed are dashed, and optimistic UCB is dash-dot. The greedy line stays flat
far above every policy that varies its spend. Matched Thompson drifts up toward greedy, annealed directed follows the
directed line, and optimistic UCB almost overlaps greedy.}\label{fig-policies}
\end{figure}

To compare the policies, we repeated the full simulated year \(20\) times with fresh noise and fresh exploration choices.
\figref{fig-policies} shows the uncertainty of each policy over the year as the median path, with shaded bands that cover the
middle half of the runs, and we call a policy \textbf{sharper} when it ends with a narrower interval.

The figure shows that \emph{where} we move the budget matters more than how much we move it. The two capped explorers
directed and eps-greedy end sharper than greedy in \(19\) and \(15\) of \(20\) runs, and they differ only in where they aim a
move of the same size. Random shifts rarely land near the informative part of a curve. Directed shifts of the same size
and frequency, in contrast, ended the year sharper than random shifts in \(18\) of the \(20\) runs, by about \(21\%\) at the
median.

Matched Thompson confirms this from another angle. It makes the same occasional move, aimed at revenue instead of
learning, and ends the year with wider uncertainty than directed exploration in \(18\) of the \(20\) runs, by about \(31\%\)
at the median. The lowest line in the figure belongs to constant rotation, which ignores revenue and sweeps the budget
across the whole curve. It therefore marks the ceiling on how fast the model could learn if earning did not matter.

\tblref{tbl-uncert} lists the final-week uncertainty of each policy on the flagship channel across the \(20\) re-runs, including
the two textbook bandit rules, Thompson sampling and UCB. Optimistic exploration (UCB) stays close to greedy: it ends
the year sharper in \(16\) of \(20\) runs, but only to a median width of \(72.4\) against greedy's \(79.3\), far above the aimed
explorers at \(54.6\). Its revenue cost is also close to greedy's, among the lowest of the exploring policies. The reason
is that its optimism tilts spend toward the channels it \emph{hopes} are strong, not toward the channels it is unsure about,
and this preference shows in the size of its moves: it took the small \(10\%\) slice on every explore week of the sweep.

Aggressive Thompson makes the opposite trade. Re-planning the whole budget every week moves spend all over the curves,
so it ends sharper than eps-greedy, but it has the highest revenue cost of the model-guided policies, as the next
sections show. All numbers in this half of the paper come from one sweep: the same eight policies, the same world, and
the same \(20\) seeds, run with the policy code in the \texttt{mmm\_loop} package and reduced by one command. This keeps the
figures and tables consistent with each other.

\begin{longtable}[]{@{}lc@{}}
\caption{Final-week \(94\%\) interval width on the half-saturation point of the flagship channel (\(\lambda_1\)), median and inter-quartile range across the \(20\) re-runs. Lower is sharper. Rows go from the widest interval (greedy) to the narrowest (the spread reference). \label{tbl-uncert}}\tabularnewline
\toprule\noalign{}
Policy & Final-week \(94\%\) width on \(\lambda_1\), median \([\)IQR\(]\) \\
\midrule\noalign{}
\endfirsthead
\toprule\noalign{}
Policy & Final-week \(94\%\) width on \(\lambda_1\), median \([\)IQR\(]\) \\
\midrule\noalign{}
\endhead
\bottomrule\noalign{}
\endlastfoot
greedy & \(79.3\ [75.8,\ 87.2]\) \\
thompson, matched & \(77.4\ [65.7,\ 83.7]\) \\
optimistic (ucb), matched & \(72.4\ [67.2,\ 85.1]\) \\
eps-greedy \(0.10\) & \(68.4\ [57.5,\ 75.9]\) \\
thompson, aggressive & \(58.4\ [54.5,\ 64.9]\) \\
annealed directed & \(57.2\ [50.3,\ 72.6]\) \\
directed \(0.10\) & \(54.6\ [46.6,\ 58.7]\) \\
spread (measurement ceiling) & \(48.9\ [42.6,\ 55.5]\) \\
\end{longtable}

\begin{figure}[H]
\centering
\includegraphics[width=0.78\textwidth]{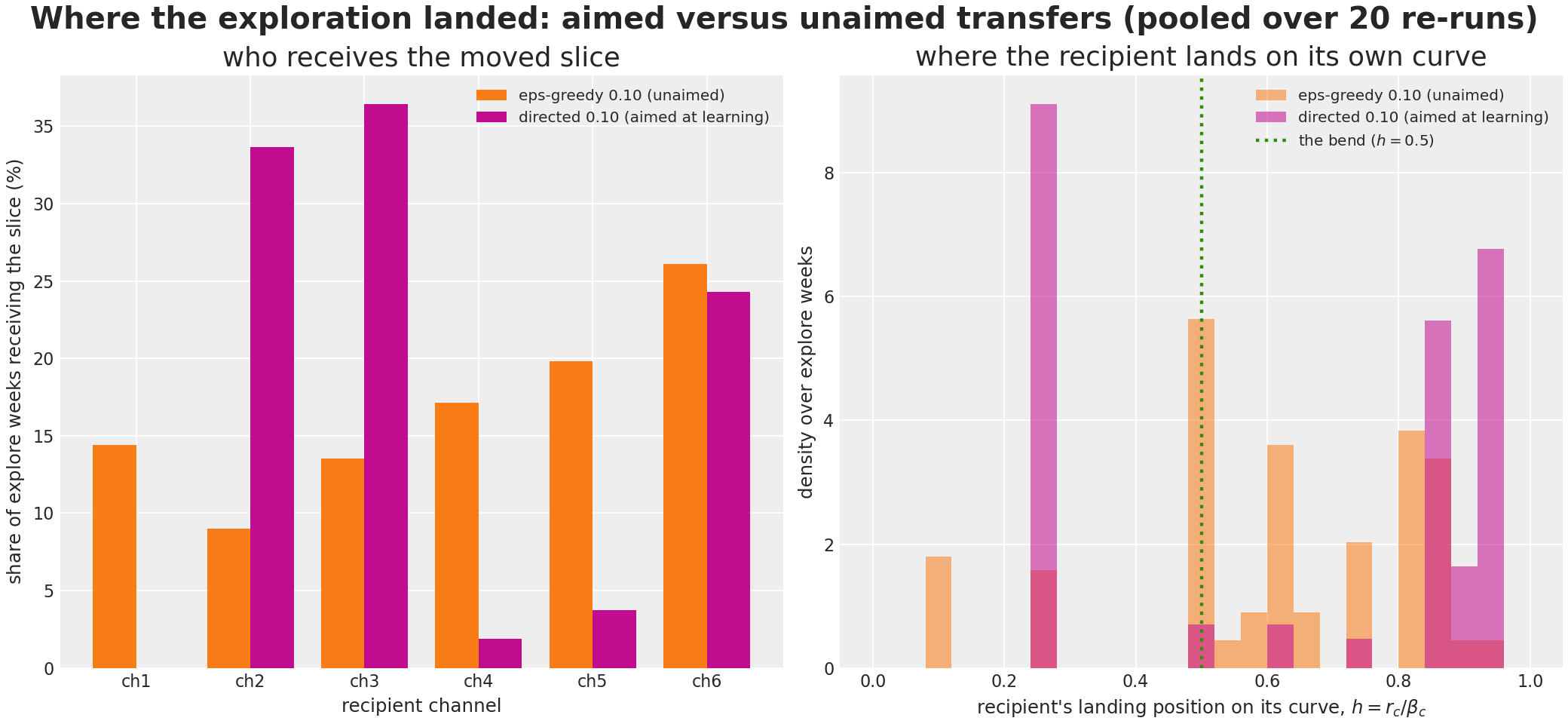}
\caption{Where the exploration landed, pooled over the \(20\) re-runs. Left: the channel that received the moved slice. Right:
where the move put that channel on its own curve, where \(0.5\) is the bend. Positions are the spend levels of that week.
Carryover damps how far the effective operating point moves in a single week, so the realized move is smaller than the
spend levels suggest. Directed exploration concentrates on the starved channel and on the unexplored parts of the
curves, while random shifts spread across channels and positions.}\label{fig-aimed}
\end{figure}

We log every exploration week, so we can also check whether directed exploration sends its moves where the model is
least sure. \figref{fig-aimed} answers in two panels, both pooled over the \(20\) re-runs. The left panel counts which channel
received each moved slice. Directed exploration concentrated its moves on a few channels, above all on the channel that
the loop otherwise leaves unfunded: it sent \(36\%\) of its moves into that starved channel, against the random explorer's
even-handed \(14\%\).

The right panel shows where each move put the recipient on its own curve. Directed moves land on the parts of the curves
that the steady plan never visits, whereas the moves of the random explorer cluster in the middle of curves that the
data already pin down. In other words, directed exploration aims at disagreement: the spend levels where the plausible
versions of a curve still contradict each other, starting with the starved channel, and not at the bend of the curve as
such. Both policies move a slice of the same size the same number of times, and directed exploration learns more because
it spends its few moves where the model is still uncertain.

\subsection{Revenue Cost}\label{revenue-cost}

\begin{figure}[H]
\centering
\includegraphics[width=0.68\textwidth]{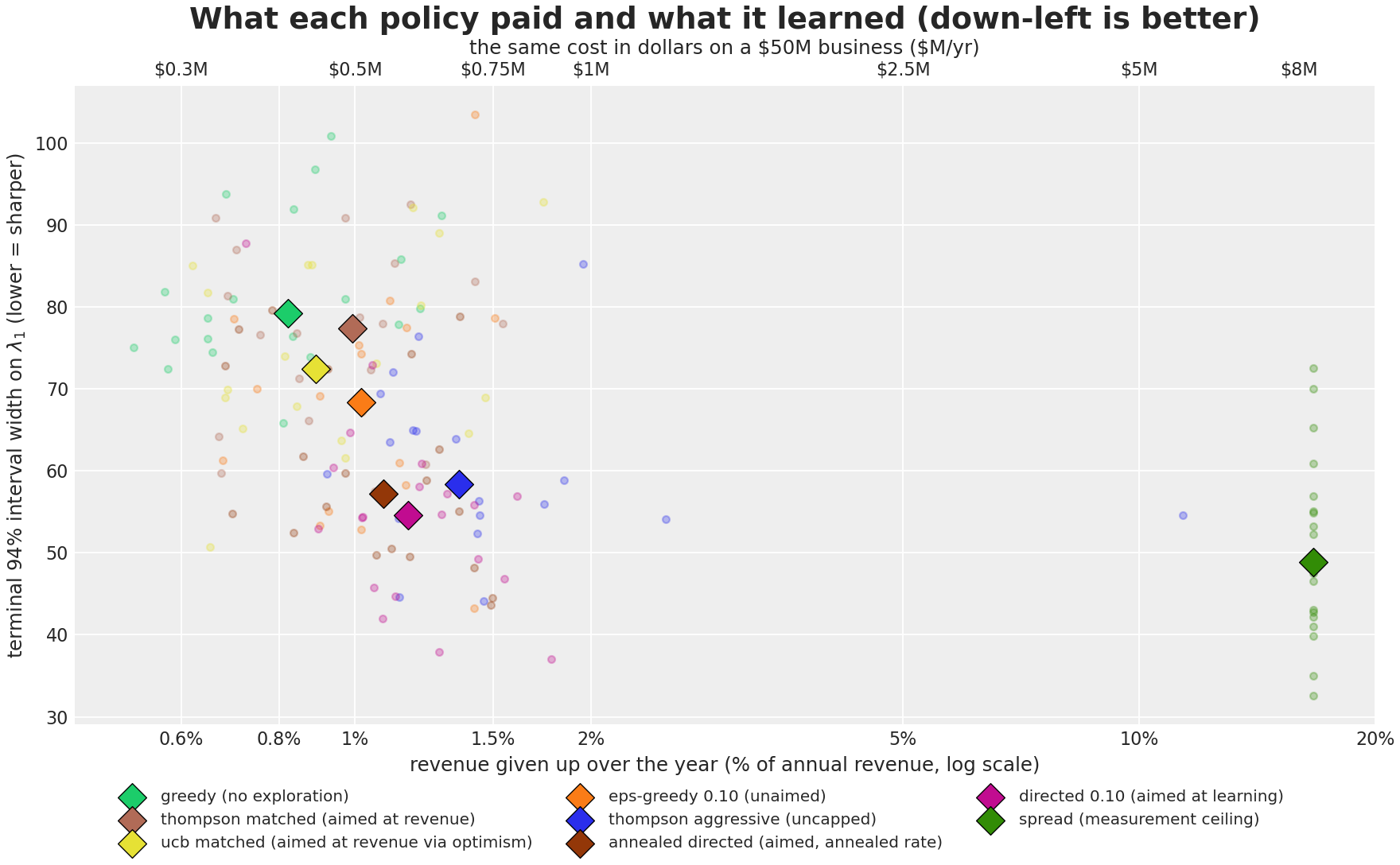}
\caption{Revenue given up as a percentage of annual revenue (horizontal, log scale) against the remaining uncertainty
(vertical), for all eight policies across \(20\) re-runs. Small dots are individual runs and diamonds are medians. Down
and to the left is better: less revenue given up and sharper curves. The dollar axis scales with revenue, so for a \$50M
advertiser \(1\%\) is about \$500k a year.}\label{fig-cost}
\end{figure}

The previous section measured what each policy learns. Next, we measure what exploring costs in revenue, against the
oracle, in each of the \(20\) re-runs. \figref{fig-cost} summarizes each simulated year in two numbers, what the policy learned
and what it gave up, and down and to the left is better on both. Recall that the capped policies move only a small fixed
slice of the budget (\(10\%\) or \(25\%\)) about one week in ten and keep the total spend unchanged. At the median, the
policies gave up the following shares of annual revenue:

\begin{itemize}
\tightlist
\item
  \textbf{Greedy:} about \(0.8\%\) of annual revenue.
\item
  \textbf{Capped explorers:} between \(0.9\%\) and \(1.2\%\).
\item
  \textbf{Aggressive Thompson:} about \(1.4\%\), because it re-plans the entire budget every week.
\item
  \textbf{Constant rotation:} about \(17\%\), which is why it is only a reference.
\end{itemize}

Read together, the two axes favor directed exploration: among the policies a team would run, it buys the most
identification (the largest reduction in uncertainty) per point of revenue given up. Constant rotation ends sharper
still, but only by giving up a sixth of revenue, because it ignores the optimizer. It marks the measurement ceiling.

\begin{figure}[H]
\centering
\includegraphics[width=0.55\textwidth]{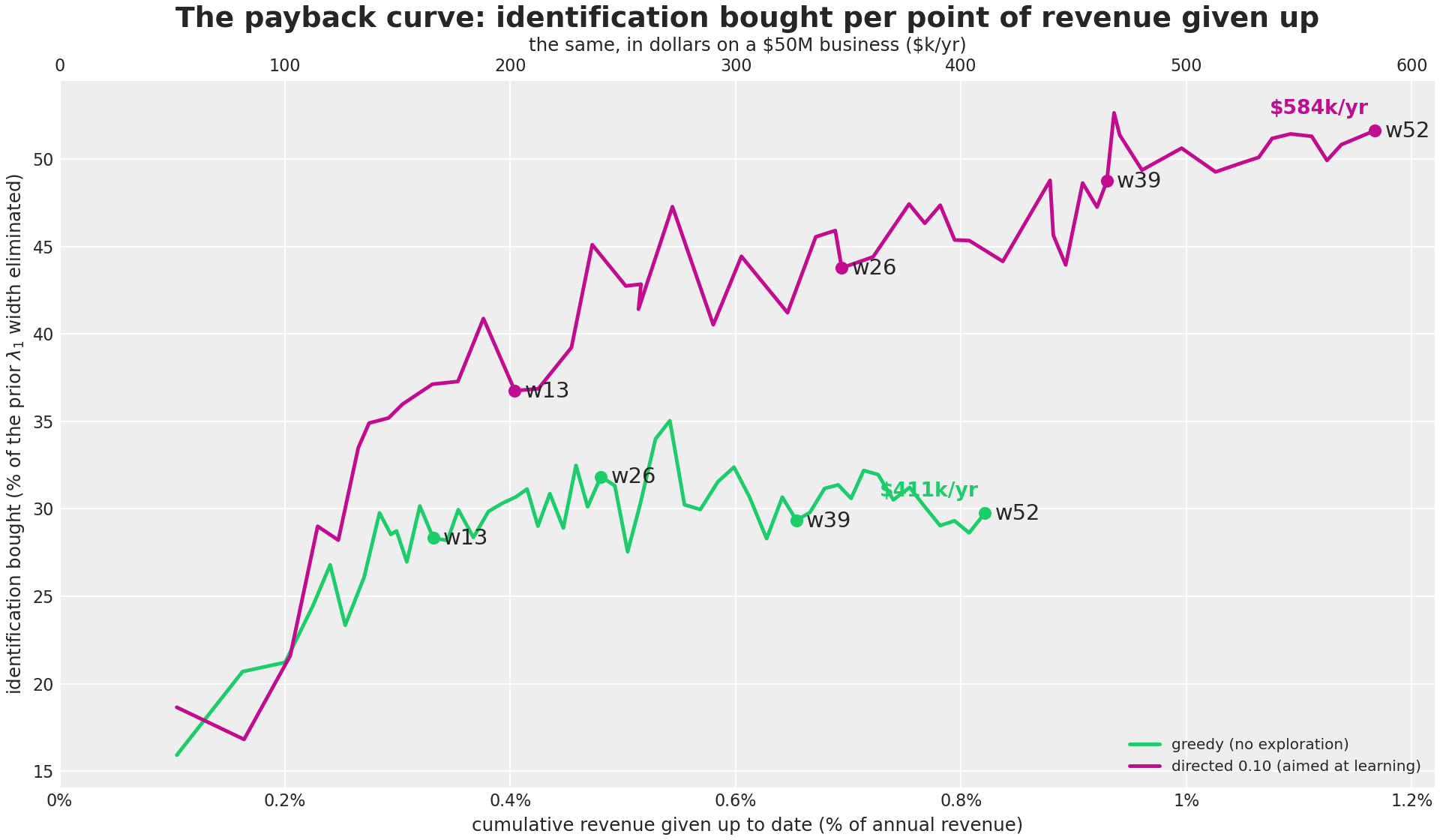}
\caption{Cumulative revenue given up (horizontal, as a percentage of annual revenue below and in dollars on the \(\$50\)M anchor
above) against the share of the starting uncertainty eliminated (vertical). Lines are medians across the \(20\) re-runs,
with quarter markers. The full year costs the directed loop about \(\$584\)k and greedy about \(\$411\)k. Most of the cost
comes early, while the learning keeps growing through the year.}\label{fig-payback}
\end{figure}

The same data show when exploration pays back. \figref{fig-payback} follows greedy and directed exploration week by week,
plotting the cumulative revenue given up against the share of the starting uncertainty that the policy has eliminated,
with both axes also in dollars on the \(\$50\)M anchor.

Both the cost and the learning come early in the year. By year end, the median directed run had given up \(1.2\%\) of
annual revenue and eliminated \(52\%\) of its starting uncertainty, against greedy's \(0.8\%\) and \(30\%\). By the time
directed exploration had spent what greedy gives up over the whole year, it had already learned more than greedy does by
year end.

How much exploration to pay for depends on the question we ask of the model. If we only need this quarter's budget
split, greedy is nearly free. Every policy that keeps the recommended split and only moves a slice delivered within
\(5\%\) of the best achievable revenue in every week of every re-run in this stationary market. These policies agree on
the split long before they agree on the curves, and the two policies that discard the split, constant rotation and
aggressive Thompson, are the exceptions.

Most teams, however, also have to defend the efficiency behind the split: the return on the next dollar in each channel.
For a well-funded channel, that return depends on the part of the curve that steady spend never visits. If the
deliverable is a credible saturation curve and not only an allocation, the greedy loop therefore cannot produce it,
however long it runs.

\subsection{Cost in Dollars}\label{cost-in-dollars}

\begin{figure}[H]
\centering
\includegraphics[width=0.9\textwidth]{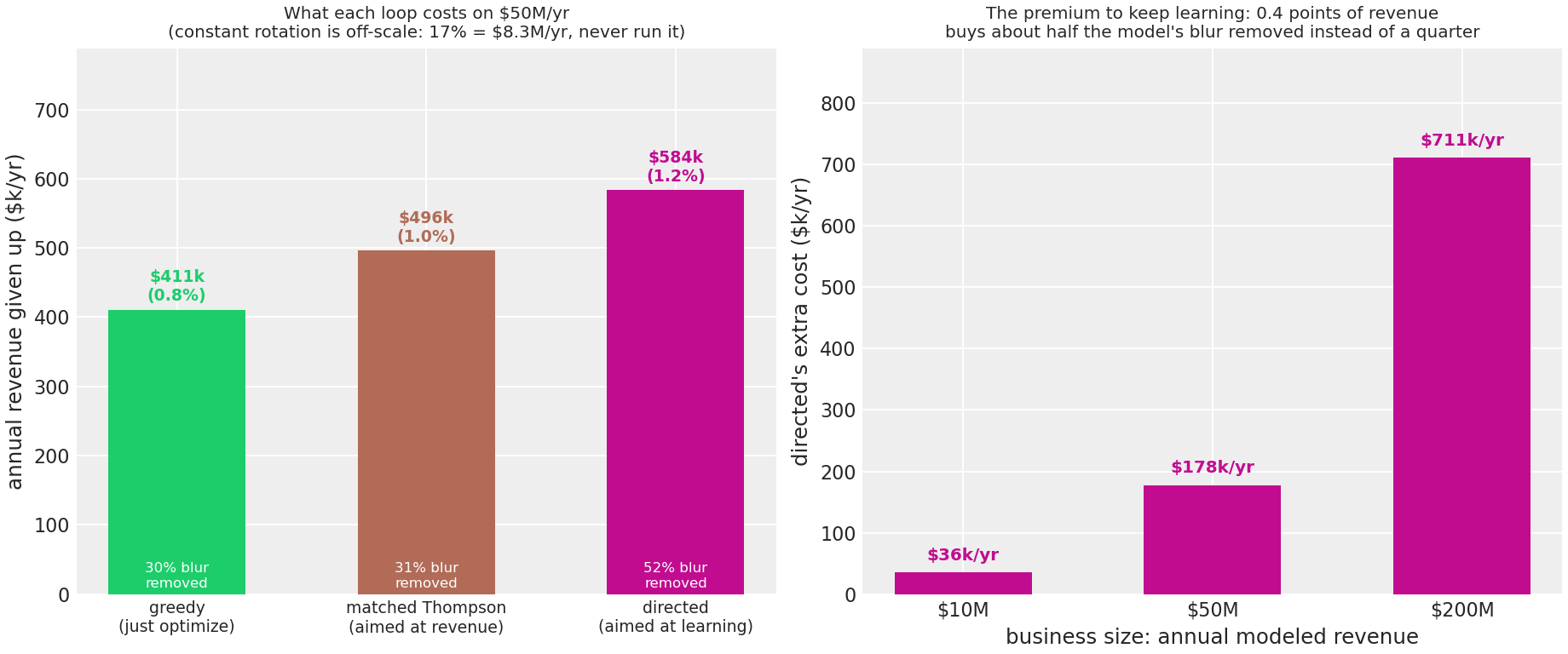}
\caption{Left: the annual revenue each loop gives up on a \$50M business, against the share of the model's blur it removes.
Constant rotation is off the scale at \$8.3M and not shown. Right: the extra cost of directed exploration over greedy,
which stays about a third of a revenue point at every business size. All amounts are the medians reported in the text
times the stated revenue.}\label{fig-dollars}
\end{figure}

To make the percentages concrete, we convert them to dollars for an illustrative advertiser with \$50 million in annual
revenue across these six channels. Each amount below is that revenue times a percentage from the previous sections, so
readers can rescale it to their own business, and \figref{fig-dollars} shows how the amounts change with the size of the
business.

The starting point is what the two-year fit leaves unused. The optimizer captured \(94.5\%\) of what a perfectly informed
allocation would earn, so the missing \(5.5\%\) of achievable revenue, about \$2.8 million a year, is lost to the model's
uncertainty. In this section we call the uncertainty about the saturation curves the model's \textbf{blur}, as in
\figref{fig-dollars}. Compared with that \$2.8 million gap, the running costs of the policies are small:

\begin{itemize}
\tightlist
\item
  \textbf{Greedy:} gives up about \(0.8\%\) of annual revenue against perfect knowledge, roughly \$411k a year, and removes
  only about \(30\%\) of the model's blur over the year.
\item
  \textbf{Directed exploration:} gives up about \(1.2\%\), roughly \$584k, an extra \$178k a year over greedy. In exchange it
  removes about \(52\%\) of the blur, over half of the model's uncertainty instead of under a third.
\item
  \textbf{Matched Thompson:} costs less, about \$496k, but learns the least of any explorer: it removes \(31\%\) of the blur,
  barely more than greedy's \(30\%\).
\item
  \textbf{Constant rotation:} gives up \(17\%\) of revenue, about \$8.3 million a year, which is why it is a measurement
  reference and not a policy.
\end{itemize}

The trade on offer is therefore about \$178k a year, roughly a third of one revenue point, to cut the model's blur
roughly in half instead of by under a third. For a \$10 million business the same premium is about \$36k, and for a
\$200 million business it is about \$711k, so it stays a small, fixed fraction of revenue at any size.

Reducing the blur buys two things, and both are worth more than the premium. The first is numbers a team can defend: a
sharper model gives credible efficiency numbers behind the split, the return on the next dollar in each channel, which a
loose fit leaves uncertain, and a sharper model also starts to close the \$2.8 million gap. The second is protection
against a wrong model. In a stable market where the model is roughly right, this protection looks expensive at \$178k a
year, but when the model is wrong about a channel, or the market moves, the same small exploration budget recovers
millions, as the next sections show. We cannot know in advance which of these markets we are in, so it pays to reduce
the blur while it is cheap.

One result here may surprise readers who know Thompson sampling, the textbook method for earning while learning. In a
fair comparison it earns the most of any explorer, but only because it aims its moves where they cost the least, which
is also where they teach the least, so it ends the year with the widest intervals of the capped explorers. Its
optimistic relative, UCB, earns as cheaply for the same reason and learns as little. The \hyperref[app-thompson]{appendix on Thompson sampling
and UCB} gives the full comparison and explains why the aggressive variant, which re-plans the full
budget, is not a fair test. For the rest of the paper, the relevant result is that directed exploration buys the most
identification per point of revenue given up among the policies a team would run.

\subsection{Step Size and Frequency}\label{step-size-and-frequency}

\begin{figure}[H]
\centering
\includegraphics[width=0.78\textwidth]{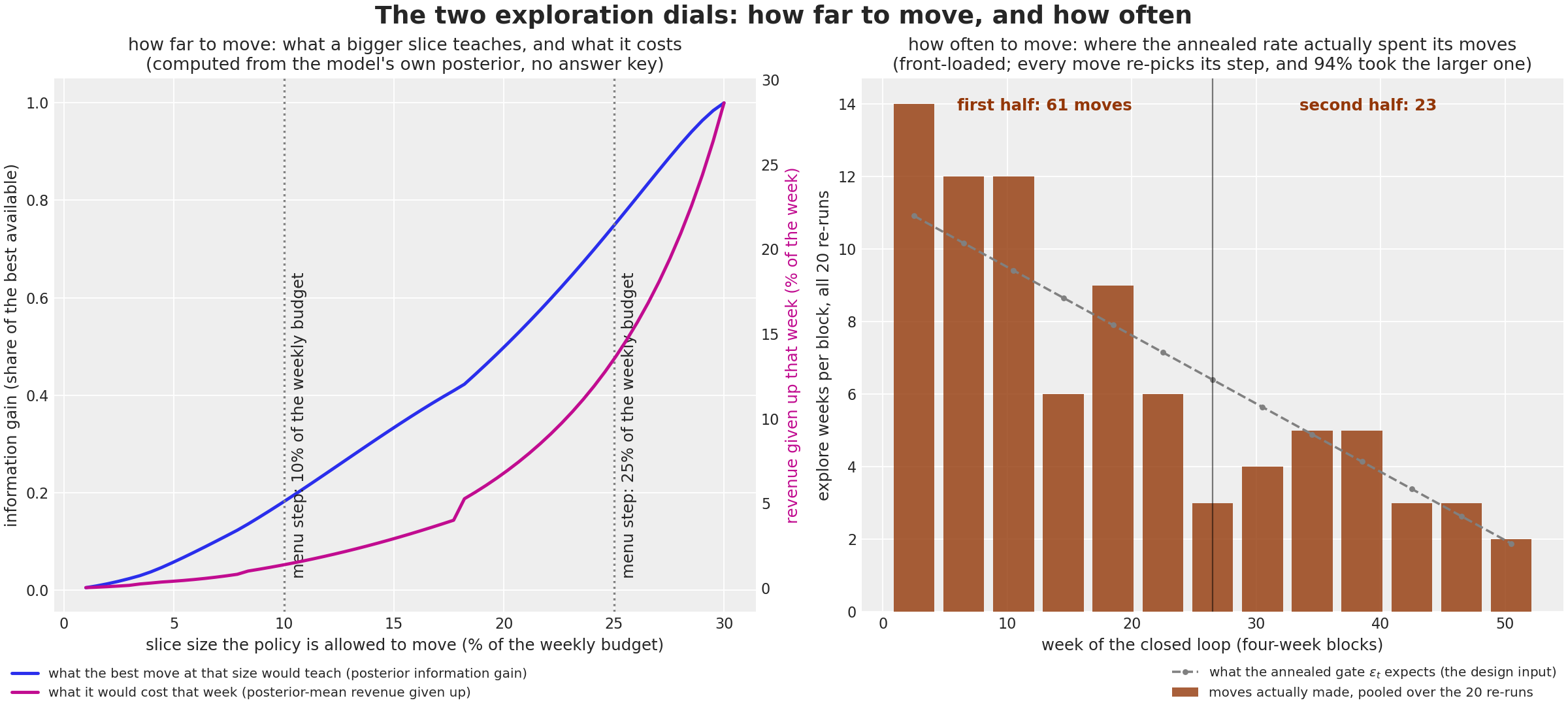}
\caption{The two exploration settings. Left, the step size: for each candidate slice size, the information the best move at
that size would give (blue) and its revenue cost that week (red), scored on the model's posterior after one quarter.
Vertical lines mark the two allowed step sizes. A quarter of the budget buys about three quarters of the available
information while the cost curve still bends upward. Right, the frequency: the explore weeks the annealed policy took,
pooled over the \(20\) re-runs in four-week blocks (bars), and the count its calendar schedule expects (dashed). The
annealed policy makes \(61\) of its \(84\) moves in the first half of the year and \(23\) in the second. The step size is not
annealed: the policy chooses it every explore week, and \(94\%\) of the \(84\) moves took the larger
slice.}\label{fig-schedule}
\end{figure}

Exploration has two settings: how far to move the budget (the step size) and how often to move it (the frequency). Each
can follow a schedule instead of a fixed value, and \figref{fig-schedule} shows one setting per panel.

The left panel justifies the two step sizes. For each candidate slice size, we ask the model two questions about its
best available move at that size: how much the move would teach the model, measured by the same information-gain score
that directed exploration maximizes, and how much revenue the move would give up that week. Both quantities come from
the posterior that the loop had after one quarter of ordinary business, so any team can run this calculation on its own
fitted model. The only input from the simulation's truth is the scale of the observation noise, which this study treats
as known.

The result supports a \emph{moderate} slice. At a \(10\%\) slice, the best available move captures only about a sixth of the
information available at any size the sweep considers (it runs to \(30\%\) of the budget), because a small move leaves
every channel close to where the plan put it. The information then climbs steeply through the middle of the range and is
most of the way up by a quarter of the budget, while the cost curve still bends upward. Beyond that point, each extra
percentage point of budget moved buys less information than the one before and costs more. The two vertical lines mark
the only sizes the explorers could use.

The right panel shows how often the annealed policy explored. Its rate follows a \emph{calendar} schedule fixed before any
run, so it does not respond to the model's confidence: the rate starts near one week in seven and falls along a straight
line to a permanent floor of one week in fifty, which averages about one week in twelve over the year. The floor stays
in place in case the market drifts.

The bars count the explore weeks the policy took, pooled over the \(20\) re-runs in four-week blocks, and the dashed line
is the count the schedule expects. Of the \(84\) moves the annealed policy made all year, \(61\) fall in the first half and
\(23\) in the second, so the schedule buys most of its learning early and then stays at the floor. The step size, in
contrast, is not annealed: the policy chooses the size on every explore week, and \(94\%\) of those \(84\) moves took the
larger slice, because the information score keeps preferring the larger move.

Across the re-runs, the annealed schedule roughly tracked the fixed rule rather than beating it. It ended sharper than
fixed directed exploration in \(9\) of \(20\) runs and cheaper in \(17\), with a slightly wider median uncertainty (\(57.2\)
against \(54.6\)) at a lower median revenue cost. This is roughly what its lower average exploration rate would predict:
it explored in about \(8\%\) of weeks against the \(10\%\) of the fixed rule. The two rules also end up close because a
market that never changes gives this schedule little to do: once the curves are pinned down, exploring early neither
helps nor hurts much. The real test of the schedule is a drifting market, such as the one in the \emph{A Market Shock}
section.

\subsection{Choosing the Settings}\label{choosing-the-settings}

We did not tune either setting on the results. The two slice sizes (\(10\%\) and \(25\%\) of the weekly budget), the cadence
of one week in ten, and the optimism weight of UCB (one and a half standard deviations) were fixed before any sweep ran.
They are the same for every policy, so no policy wins because it was tuned harder than another.

Instead, we chose them on grounds a planner would recognize, not on anything the simulation knows. A slice of a tenth to
a quarter of one week's budget is within the gap between plan and actual that most teams already accept, and it leaves
the total spend and every guardrail unchanged. At one week in ten, it costs about one point of annual revenue, a number
a marketing team can approve.

The left panel of \figref{fig-schedule} supports these sizes, and it needs only the model's own posterior. For each candidate
slice size, a team can score the best move at that size by how much the plausible curves of the posterior disagree about
it, price the same move at the posterior mean, and then find the size where the information curve starts to flatten
while the cost curve still bends upward. On our posterior after one quarter, a \(10\%\) slice captured about a sixth of
the available information for about \(1.3\%\) of that week's revenue, while a \(25\%\) slice captured about three quarters
of it for about \(14\%\) of that week's revenue. One such week in ten is close to the \(1.2\%\) annual cost that directed
exploration ran up, and a team can run this sweep on its own fitted model before the quarter starts.

Two free checks tell a team when to change the settings. If the uncertainty intervals of the saturation estimates no
longer shrink from quarter to quarter, the loop has stopped learning, and the settings should go up. If instead the
recommended split changes materially at every re-fit, the loop already gets variation for free, and the settings can
come down. The risk itself should be limited directly instead of through the settings: cap the slice per channel, hold
the total constant, and keep the guardrails the planners already use, so that a bad exploration week stays small.

Deliberate variation has one more benefit that these figures do not show. Each exploratory move is random, with its
probability recorded, so each one is a small randomized experiment. A log of such moves can therefore answer causal
questions that a greedy history cannot, as we describe in the \hyperref[app-log]{appendix on reusing the exploration log}.

\section{A Misjudged Channel}\label{a-misjudged-channel}

So far, the model's starting beliefs were roughly right and the simulated market never changed. In this regime a
revenue-maximizing budget is already close to optimal, so exploration is a small cost paid for sharper estimates. A
skeptical marketer will point out, however, that a learning loop should also find \emph{more} revenue, not only improve the
estimates, so we ran the same simulation in a regime where the model starts out wrong.

We changed the simulated market in one way: one of the six channels, the one the loop otherwise leaves unfunded, is in
truth the most efficient channel in the mix. It saturates late and has a high return, and a perfectly informed budget
gives it just over a quarter of the total spend. We call this channel the \textbf{hidden gem}.

The model, however, starts convinced that the channel is weak and expensive and, because the team has barely funded it,
very unsure about it. Everything else is unchanged: the closed loop, the budget, the noise, and the other channels. This
is the common situation of a channel that a team underrates and therefore never tests, and field experiments have
repeatedly found confident model-based estimates of a channel's return to be badly off \citep{blake2015}.

\begin{figure}[H]
\centering
\includegraphics[width=0.72\textwidth]{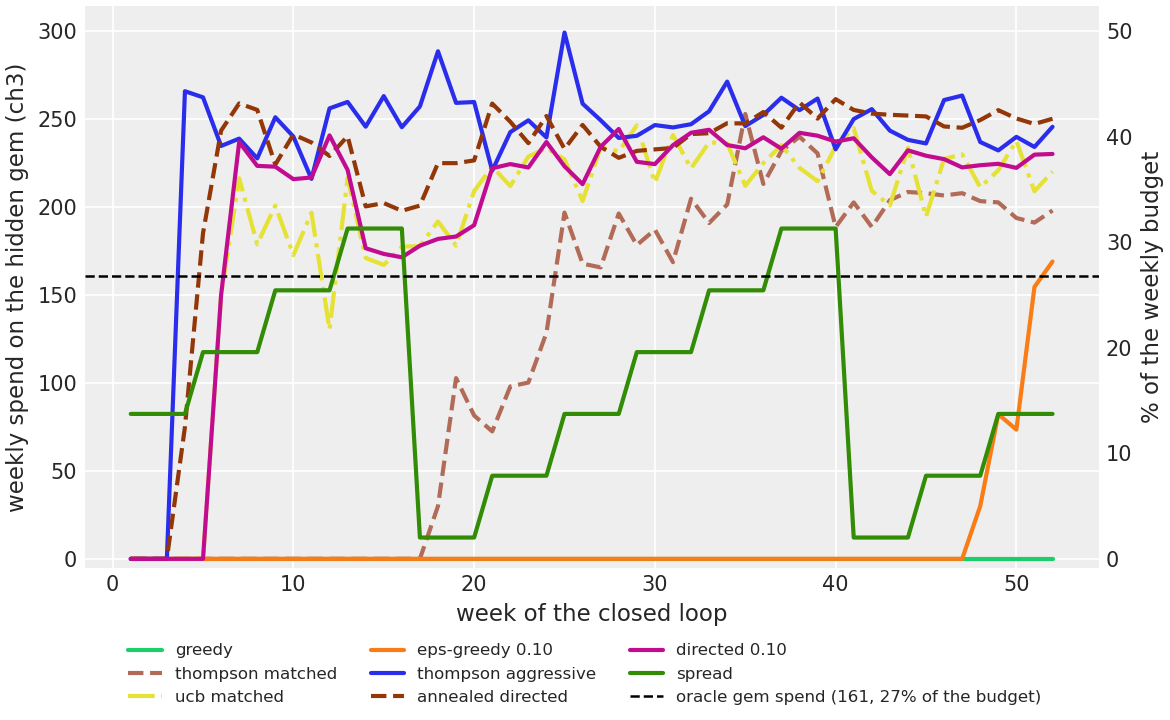}
\caption{Weekly spend on the hidden gem (median across the \(20\) re-runs) for all eight policies. The dashed line is the oracle
spend on the gem, \(161\) per week, just over a quarter of the budget. Greedy never funds the gem and stays at zero all
year. The aimed and aggressive explorers find it within a few weeks and reallocate past the oracle level. Capped matched
Thompson climbs more slowly, and eps-greedy finds it only late.}\label{fig-trap}
\end{figure}

\figref{fig-trap} tracks the weekly spend on the hidden gem. The greedy loop puts the money where the model sees the highest
return, and the model does not see the gem, so greedy keeps its spend near zero all year. Nothing corrects the mistake,
because greedy only collects data on the channels it already funds, and more data of the same kind does not help.

Every exploring policy, in contrast, eventually moves a slice of budget onto the gem, observes its true return, and
reallocates toward it. The aimed explorers, directed and annealed exploration among them, point their moves at the
channel the model is least sure about, so they find the gem fastest. Aggressive Thompson finds it as quickly, because it
re-plans the whole budget every week and its moves cover all channels.

\begin{figure}[H]
\centering
\includegraphics[width=0.72\textwidth]{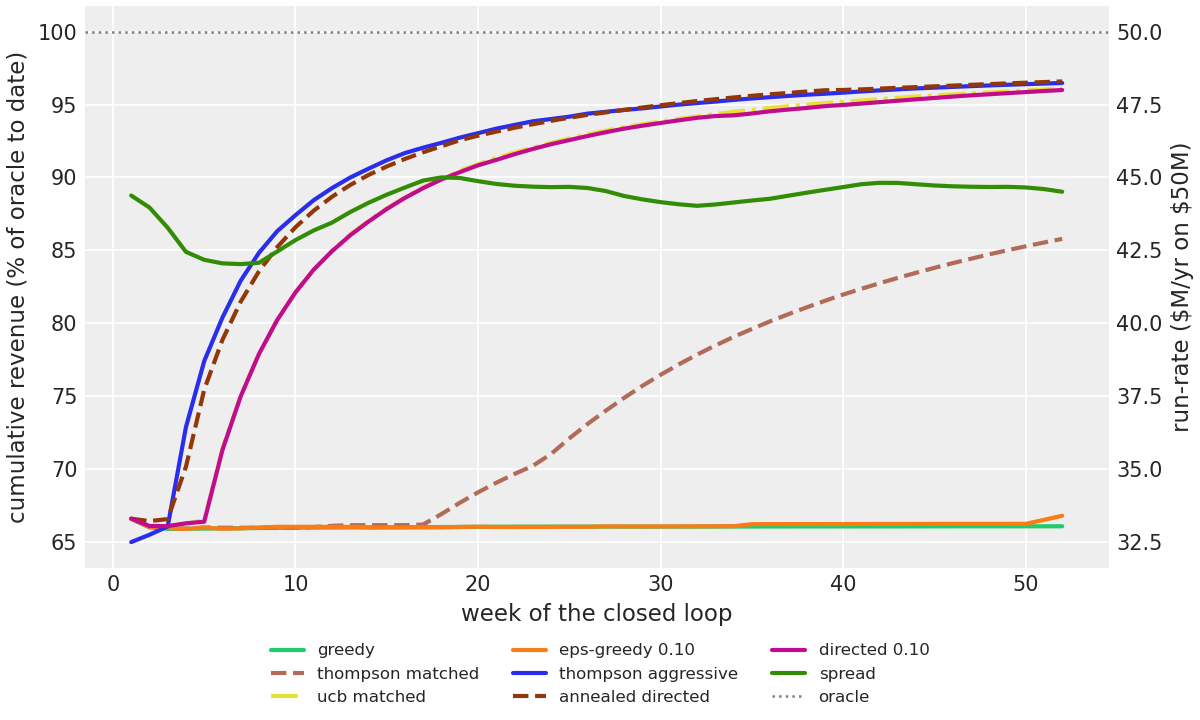}
\caption{Cumulative revenue as a percentage of the perfectly informed allocation, week by week (median across the \(20\)
re-runs), for all eight policies in the hidden-gem regime. Greedy and eps-greedy level off near \(66\%\) because they do
not reliably fund the gem. The aimed and aggressive explorers climb toward the oracle as they find the channel, and
capped matched Thompson follows more slowly.}\label{fig-earn}
\end{figure}

\figref{fig-earn} turns to revenue and shows the cumulative revenue as a share of what a perfectly informed allocation would
earn. Across the \(20\) re-runs, greedy gave up about a third of achievable revenue at the median (\(34\%\)). This loss
comes from a misallocation that the loop never corrects, and greedy never once funded the gem (\(0\) of \(20\) runs).

Every policy that keeps probing the unfunded channel recovers most of that gap, at different speeds, while the random
explorer probes it too rarely to recover it:

\begin{itemize}
\tightlist
\item
  \textbf{Random shifts:} the random explorer found the gem in only \(10\) of the \(20\) runs, so at the median it stays close to
  greedy (about \(33\%\) given up).
\item
  \textbf{Aimed and aggressive explorers:} directed exploration gave up only \(4.0\%\), annealed directed \(3.4\%\), aggressive
  Thompson \(3.5\%\), and optimistic UCB \(3.9\%\). All of them find and fund the gem in almost every run.
\item
  \textbf{Matched Thompson:} gave up \(14.2\%\) at the median and funded the gem in \(15\) of \(20\) runs. It moves only one small
  slice about one week in ten and aims it at revenue instead of at the unknown channel, so it finds the gem slowly.
\item
  \textbf{Constant rotation:} gave up only \(11.0\%\). Its schedule visits the gem by design, at the cost of ignoring revenue
  everywhere else all year.
\end{itemize}

Random moves are therefore not enough, and neither is a slow capped move aimed at revenue: a move has to aim at what the
model does not know, or be frequent enough to cover all channels. In the stationary market, exploration was a small
cost. In this regime it is a large gain, because aimed exploration earns the revenue that greedy leaves unused.

In dollars, for the same illustrative \$50 million advertiser, the sign of the result changes. In the stationary market,
directed exploration cost about \$178k a year over greedy. In this regime it \emph{earns} about \$14.9 million a year over
greedy at the median, and the other aimed and aggressive explorers recover about the same: annealed directed (\$15.2M),
aggressive Thompson (\$15.2M) and optimistic UCB (\$15.0M). Greedy leaves this much unused because it never tests a
channel it has judged in advance.

\begin{figure}[H]
\centering
\includegraphics[width=0.66\textwidth]{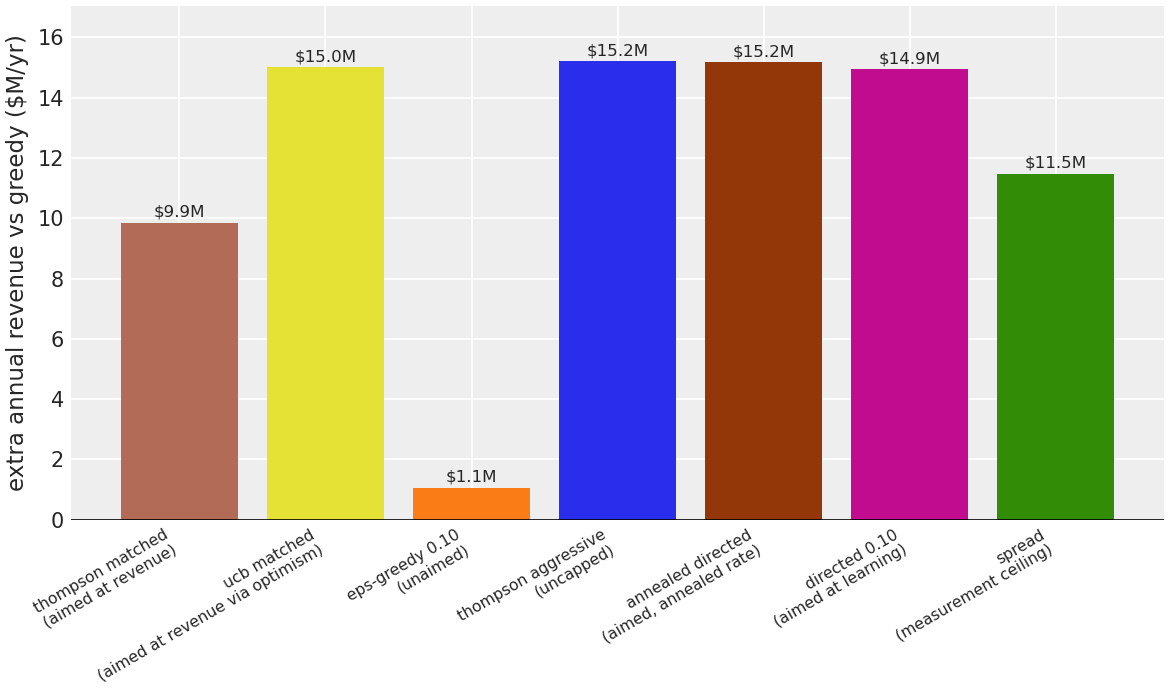}
\caption{Extra annual revenue over greedy in the hidden-gem regime for a \$50M advertiser, as medians over \(20\) seeds, for the
seven non-greedy policies. The aimed and aggressive explorers (directed, annealed directed, aggressive Thompson,
optimistic UCB) each recover about \$15M a year. Constant rotation recovers about \$11.5M by visiting every channel, at
a high cost of its own. Capped matched Thompson recovers about \$10M, and the random explorer only about \$1M, because
it often never finds the gem.}\label{fig-dollars-hard}
\end{figure}

The other policies gain less, as \figref{fig-dollars-hard} shows. The random explorer earns only about \$1.1 million, because in
half of the runs it never finds the gem. Matched Thompson earns less, about \$9.8 million, because its slow slice aimed
at revenue takes longer to find the gem. Constant rotation earns about \$11.5 million, but only by giving up revenue
everywhere else.

These are medians across the same \(20\) re-runs, and the pattern holds run by run: directed and optimistic UCB beat
greedy in \(19\) of \(20\) runs, annealed directed and aggressive Thompson in all \(20\), and even capped matched Thompson in
\(17\), while greedy funds the gem in none. The direction does not depend on the draw either. Greedy cannot learn about a
channel it does not fund, so any starting model that is confidently wrong about such a channel gives the same sign.

\textbf{Remark:} The size of this result depends on our setup, but its direction does not. We chose a single, large, fully
misjudged channel to make the mechanism visible, so the size of the gap, a third of revenue, is specific to how wrong we
made the starting model. The direction is general: whenever the model is materially wrong about a channel that a
revenue-maximizing budget does not probe, the error persists because greedy never collects the data that would fix it,
and a little exploration turns the error into recovered revenue.

Together, the two regimes give the full answer. When the model is already good and the market is stable, greedy is close
to optimal and exploration is a small cost. In contrast, when the model is wrong, or the market moves so that the
previous fit becomes wrong, exploration is how the loop finds revenue that greedy cannot see. We cannot know in advance
which regime we are in, which is why we keep a little exploration on at all times.

\subsection{A Market Shock}\label{a-market-shock}

The hidden-gem regime asks what happens when the model \emph{starts} wrong, but a greedy loop can also miss a change when the
model starts right and the \emph{market} moves. To test this, we kept everything the same but made the true strength of the
hidden gem change over time: the gem is a modest channel for the first half of the year, and at a mid-year shock its
true return jumps up. This is the one non-static market in the paper, and it addresses the concern about drift from the
introduction.

\begin{figure}[H]
\centering
\includegraphics[width=0.82\textwidth]{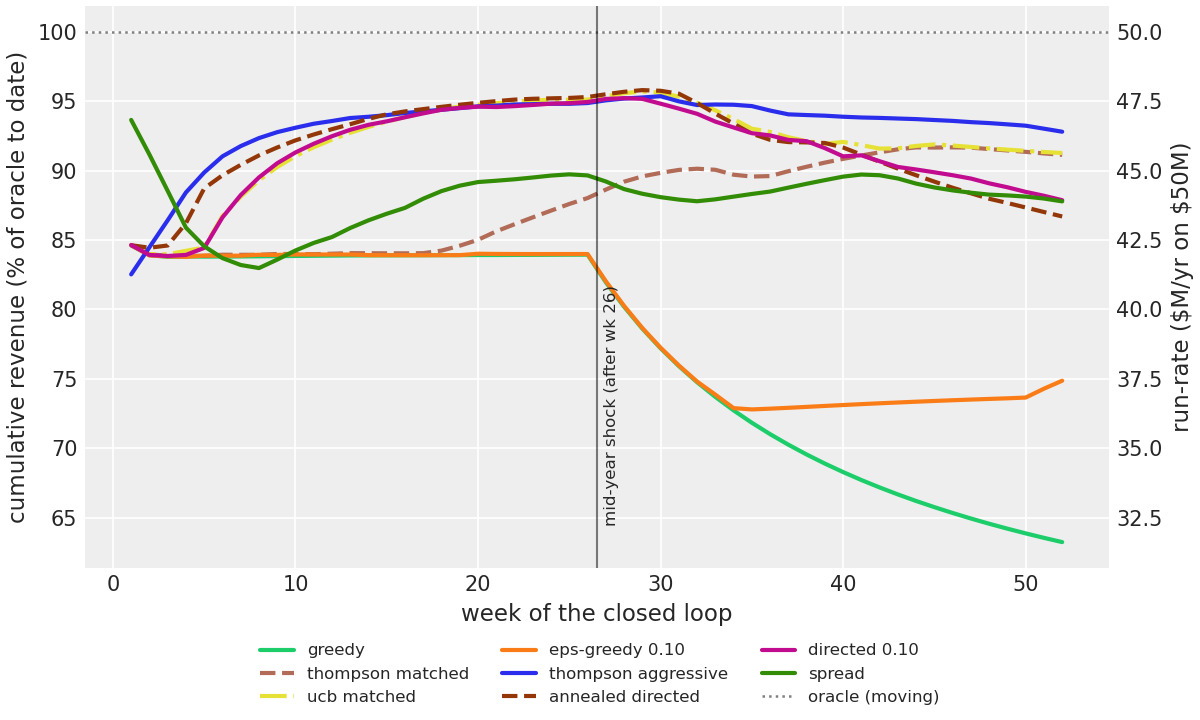}
\caption{Cumulative revenue as a share of the moving oracle, week by week, for all eight policies (median across the \(20\)
re-runs), with the mid-year shock at week \(26\) marked. Before the shock the policies are close. After it the oracle
jumps, and the share of greedy and eps-greedy drops because they cannot capture a jump on a channel they do not fund.
The explorers that already fund the gem recover toward the oracle.}\label{fig-shock}
\end{figure}

\figref{fig-shock} shows the cumulative revenue as a share of the \emph{moving} oracle, median across \(20\) re-runs, with the shock at
week \(26\), and the year falls into three phases. Before the gem pays off, greedy is slightly ahead, because the
explorers pay a small cost to probe a channel that does not yet pay off. Around mid-year, the carryover of the modest
gem has built up, and the explorers that found it catch up with greedy.

After the shock, the oracle jumps, because the best allocation now moves budget into the gem. Greedy never funded the
gem, so it cannot capture the jump and does not register that anything changed, and its share of the new, higher oracle
drops and stays down. The explorers, which already fund the channel, dip briefly because the oracle jumps faster than
they can reallocate, and then recover toward the oracle.

In dollars, the result has the same sign as in the hidden-gem regime, with one difference. Over the full year, greedy
gave up about \(37\%\) of the moving oracle and captured the surge in \(0\) of \(20\) runs. Every probing policy beat it, but
here the fastest reallocators lead, not the uncertainty-aimed policy:

\begin{itemize}
\tightlist
\item
  \textbf{Aggressive Thompson:} earned about \$14.8 million a year over greedy (\(20\) of \(20\) runs).
\item
  \textbf{Optimistic UCB:} earned about \$14.8 million (\(19\) of \(20\) runs).
\item
  \textbf{Matched Thompson:} earned \$14.0 million (\(18\) of \(20\) runs).
\item
  \textbf{Directed exploration:} earned \$12.3 million (\(19\) of \(20\) runs).
\item
  \textbf{Annealed directed:} earned \$11.7 million (\(20\) of \(20\) runs).
\item
  \textbf{Random shifts:} the random explorer earned \$6.5 million (\(16\) of \(20\) runs).
\end{itemize}

Unlike in the static hidden-gem regime, the revenue-aimed rules lead here, because a sudden jump rewards moving budget
onto the gem as soon as it is found, and the aggressive and revenue-aimed rules do that. Directed exploration, in
contrast, still spreads its attention over whatever else the model is unsure about, so it reallocates a step more
slowly.

The random explorer did better than in the static hidden-gem regime, but it stays the weakest of the probing policies,
because it finds the surge only about half the time. Overall, the lesson is the same as in the hidden-gem regime, with
the error coming from the market instead of the prior: when a channel that greedy does not measure becomes valuable,
only a loop that keeps probing can follow it.

\section{Boundary Conditions}\label{boundary-conditions}

The regimes above are two chosen extremes: a calm, roughly right market where exploration is a small cost, and a
misjudged or shifting market where it recovers a third of revenue. To find where the line between them falls, we ran a
separate sweep with fewer policies but more \emph{worlds}, using the six policies that were cheap to run at scale: greedy,
directed, eps-greedy, aggressive Thompson, optimistic UCB, and the spread reference.

The sweep covers three kinds of worlds. In the smooth-drift worlds, one channel drifts smoothly, with two re-fit
cadences and two starvation depths. In the change-point world, an abandoned channel changes abruptly, and the
twelve-channel world is a market with a weak drifting tail. Every configuration has \(20\) seeds. These worlds differ from
the three above and have their own oracle scales, so they show \emph{when} exploration wins, and their dollar figures are not
comparable to the main runs.\footnote{The boundary-condition sweeps are a separate exploratory study with their own worlds and scales.
  Their code and raw outputs are archived on the branch of pull request 20 in this repository. They are not part of
  the packaged reproduction pipeline of the repository, which covers every other number in this paper.}

One mechanism organizes the whole map, which we call \textbf{endogenous blindness}: a policy only learns about the channels
it funds. If greedy puts close to zero budget on a channel, it collects close to zero data there, so its next re-fit
does not change its view of that channel. Exploration helps only when it buys observations that greedy would never
collect \emph{and} the loop can still turn them into a better allocation.

This gives two necessary conditions. First, greedy must be blind: if the change happens on a channel that greedy already
funds, greedy tracks it on its own. Second, the loop must be live: if the fit is frozen, the observations that
exploration pays for are never used.

In the smooth-drift worlds, exploration wins only in a narrow case (\tblref{tbl-drift}): an explorer wins outright only when the
drifting channel is deeply starved \emph{and} the loop keeps re-fitting quarterly. When the channel is only mildly starved,
greedy funds and tracks it, and when the fit is frozen, no policy can learn, so in both cases greedy wins or ties at the
median.

\begin{longtable}[]{@{}
  >{\raggedright\arraybackslash}p{(\linewidth - 10\tabcolsep) * \real{0.3750}}
  >{\centering\arraybackslash}p{(\linewidth - 10\tabcolsep) * \real{0.1000}}
  >{\centering\arraybackslash}p{(\linewidth - 10\tabcolsep) * \real{0.1125}}
  >{\centering\arraybackslash}p{(\linewidth - 10\tabcolsep) * \real{0.1375}}
  >{\centering\arraybackslash}p{(\linewidth - 10\tabcolsep) * \real{0.1875}}
  >{\centering\arraybackslash}p{(\linewidth - 10\tabcolsep) * \real{0.0875}}@{}}
\caption{Smooth-drift sweep: median revenue given up as \(\%\) of the oracle of each world across \(20\) seeds (the regret defined earlier, so lower is better). \(^\ast\) marks the one configuration where an explorer (directed) beats greedy on median dollars (\(15\) of \(20\) seeds). ``fit-once'' freezes the model after the first fit, and ``q13'' re-fits every \(13\) weeks. Deep starvation floors the drifting channel harder early. With a frozen fit and deep starvation, greedy is badly blinded and gives up \(14.2\%\), but no policy can win because none can learn. \label{tbl-drift}}\tabularnewline
\toprule\noalign{}
\begin{minipage}[b]{\linewidth}\raggedright
Config (median revenue given up, \% of oracle; lower better)
\end{minipage} & \begin{minipage}[b]{\linewidth}\centering
greedy
\end{minipage} & \begin{minipage}[b]{\linewidth}\centering
directed
\end{minipage} & \begin{minipage}[b]{\linewidth}\centering
eps-greedy
\end{minipage} & \begin{minipage}[b]{\linewidth}\centering
aggr. Thompson
\end{minipage} & \begin{minipage}[b]{\linewidth}\centering
spread
\end{minipage} \\
\midrule\noalign{}
\endfirsthead
\toprule\noalign{}
\begin{minipage}[b]{\linewidth}\raggedright
Config (median revenue given up, \% of oracle; lower better)
\end{minipage} & \begin{minipage}[b]{\linewidth}\centering
greedy
\end{minipage} & \begin{minipage}[b]{\linewidth}\centering
directed
\end{minipage} & \begin{minipage}[b]{\linewidth}\centering
eps-greedy
\end{minipage} & \begin{minipage}[b]{\linewidth}\centering
aggr. Thompson
\end{minipage} & \begin{minipage}[b]{\linewidth}\centering
spread
\end{minipage} \\
\midrule\noalign{}
\endhead
\bottomrule\noalign{}
\endlastfoot
q13, mild starvation & \(1.07\) & \(1.55\) & \(1.57\) & \(2.47\) & \(14.56\) \\
q13, deep starvation & \(2.97\) & \(2.68^\ast\) & \(3.21\) & \(3.41\) & \(15.10\) \\
fit-once, mild starvation & \(4.45\) & \(4.66\) & \(4.52\) & \(5.33\) & \(14.56\) \\
fit-once, deep starvation & \(14.20\) & \(14.24\) & \(14.14\) & \(15.54\) & \(15.10\) \\
fit-once, de-saturating & \(0.36\) & \(0.78\) & \(0.50\) & \(1.28\) & \(11.19\) \\
\end{longtable}

A clear win therefore needs the change to happen where greedy is not looking, while the loop can still learn. A
change-point world does this (\tblref{tbl-cp}): the drifting channel starts as the weakest arm, so greedy abandons it, and then
jumps abruptly to the strongest arm mid-year. Aggressive Thompson beats greedy in \(17\) of \(20\) seeds with weekly
re-fits, and under the more realistic quarterly cadence it beats greedy by \emph{more} (\(15\) of \(20\)), so the win does not
depend on weekly re-fits.

\begin{longtable}[]{@{}
  >{\raggedright\arraybackslash}p{(\linewidth - 6\tabcolsep) * \real{0.2826}}
  >{\raggedright\arraybackslash}p{(\linewidth - 6\tabcolsep) * \real{0.4130}}
  >{\centering\arraybackslash}p{(\linewidth - 6\tabcolsep) * \real{0.1522}}
  >{\centering\arraybackslash}p{(\linewidth - 6\tabcolsep) * \real{0.1522}}@{}}
\caption{Change-point sweep, \(20\) seeds. Aggressive Thompson is the clear winner in both cadences. Optimistic UCB loses here, because with a low half-saturation on the drifting channel it tilts the budget the wrong way. \label{tbl-cp}}\tabularnewline
\toprule\noalign{}
\begin{minipage}[b]{\linewidth}\raggedright
Change-point config
\end{minipage} & \begin{minipage}[b]{\linewidth}\raggedright
policy
\end{minipage} & \begin{minipage}[b]{\linewidth}\centering
revenue given up \(\%\)
\end{minipage} & \begin{minipage}[b]{\linewidth}\centering
wins / \(20\)
\end{minipage} \\
\midrule\noalign{}
\endfirsthead
\toprule\noalign{}
\begin{minipage}[b]{\linewidth}\raggedright
Change-point config
\end{minipage} & \begin{minipage}[b]{\linewidth}\raggedright
policy
\end{minipage} & \begin{minipage}[b]{\linewidth}\centering
revenue given up \(\%\)
\end{minipage} & \begin{minipage}[b]{\linewidth}\centering
wins / \(20\)
\end{minipage} \\
\midrule\noalign{}
\endhead
\bottomrule\noalign{}
\endlastfoot
weekly re-fit (greedy \(10.0\%\)) & aggressive Thompson & \(8.7\) & \(17\) \\
& eps-greedy & \(9.5\) & \(12\) \\
& directed & \(9.9\) & \(10\) \\
& optimistic UCB & \(13.5\) & \(3\) \\
quarterly re-fit (greedy \(29.3\%\)) & aggressive Thompson & \(25.3\) & \(15\) \\
& eps-greedy & \(27.2\) & \(11\) \\
& directed & \(27.0\) & \(12\) \\
& optimistic UCB & \(29.6\) & \(6\) \\
\end{longtable}

Two negative results mark the limits of this win. First, freezing the fit blinds every policy equally, so no policy wins
even when greedy starves the channel (\tblref{tbl-drift}, fit-once row). Second, blindness alone is not enough: in the
twelve-channel market, greedy is fully blind on the weak tail, but only optimistic UCB captures it, beating greedy in
\(19\) of \(20\) seeds. The uncertainty-aimed explorers lose there, because with many channels a move aimed at raw
uncertainty is spread too thin to land on the channel that matters. This is the setting that the optimism of UCB fits,
which is why the \hyperref[app-thompson]{appendix on Thompson sampling and UCB} points here.

In practice, the whole map says to keep a little exploration on at all times, to aim it, and to match how aggressive it
is to how fast the market moves. The right exploration rate depends on the regime, and more exploration is not always
better.

\section{Conclusion}\label{conclusion}

\subsection{Key Findings}\label{key-findings}

We draw five general lessons from this study:

\begin{itemize}
\tightlist
\item
  \textbf{Conflict between optimization and measurement:} marketers like to say that you cannot optimize what you cannot
  measure\footnote{The maxim is usually credited to Peter Drucker, although there is no record of him saying it. The idea goes
    back to Lord Kelvin's 1883 lecture on measurement, and W. Edwards Deming, who often gets the attribution too, in
    fact argued the opposite, calling it \href{https://deming.org/myth-if-you-cant-measure-it-you-cant-manage-it/}{``a costly
    myth''}.}. Our results show that the reverse also holds: a budget that maximizes this quarter's return produces
  data that cannot defend next quarter's recommendation.
\item
  \textbf{An early warning sign:} on any live MMM, if the uncertainty ranges of the saturation estimates no longer shrink as
  data accumulate, the loop is starving the model.
\item
  \textbf{An affordable remedy:} moving a small slice of spend about one week in ten kept the model learning for about one
  percent of annual revenue. Aiming those moves at what the model is most unsure about bought about half as much
  learning again at the median, though with a wide spread from run to run.
\item
  \textbf{Uncertainty as the signal:} every warning sign in this study is in the uncertainty of the model, not in its best
  guess, so a model that reports each curve as a single number would have looked equally confident all year while
  staying wrong. The width of the uncertainty bands, and whether it still shrinks, tells us whether the model is
  learning, which channels are well measured, and where the next dollar of exploration would teach the most. Bayesian
  models keep this information, which is why we use them instead of point estimates alone.
\item
  \textbf{Decisions as the goal:} the deliverable is a better budget decision, and the model is a means to it. The optimizer
  built on the loose two-year fit already captured \(94.5\%\) of the achievable revenue, and every plan-following policy
  allocated within \(5\%\) of the best split in every week of every re-run of the stationary market (in the harder
  regimes, the split is what greedy gets wrong). A first MMM therefore only has to be good enough to enter the planning
  cycle. Inside the loop, with deliberate variation and occasional experiments, it improves every quarter, while a model
  held back until it is perfect never learns.
\end{itemize}

These magnitudes are medians across \(20\) re-runs of the simulated year that vary the market noise, the random choices of
the policies, and the model fitting. Run by run, directed exploration finished sharper than the matched random explorer
in \(18\) of \(20\) runs and sharper than the revenue-aimed matched Thompson in \(18\) of \(20\). Across the seven active
policies, the directed family, fixed or annealed, ended sharpest in \(14\) of \(20\) runs, and the greedy loop ended
blurriest of all seven in \(8\).

The two-year fit and the mechanism figures describe one featured run, while the policy comparisons use all twenty. One
simulated market, however, cannot show how the results depend on the shape of the world. The ordering comes from the
structure of the optimize-then-refit loop itself, but the specific magnitudes belong to this simulated market.

\subsection{Limitations}\label{limitations}

We see three limitations:

\begin{itemize}
\tightlist
\item
  \textbf{Mostly static markets:} outside the market-shock case, the true curves never move, so every week of data keeps its
  full value. Real channels drift, however, and this changes the trade-off in a way this study does not capture. Drift
  makes the case for deliberate variation stronger, because a moving curve has to be tracked, and tracking needs a
  steady supply of informative data. Drift also limits how much any single week of history can tell us, so spending the
  most recent weeks on uninformative steady budgets costs more.
\item
  \textbf{Fast drift:} under fast drift the trade-off can reverse, toward re-fitting more often and exploring less, because
  information about a moving curve loses value over time. This is the setting of the non-stationary bandit literature
  \citep{garivier2011,besbes2014}, and a mostly static study cannot say which setting a given market is
  in.
\item
  \textbf{Pace:} the gaps between the policies in \figref{fig-policies} take a full year of weekly re-fits to develop, but this year
  is the measurement window, not the payback period. The budget split is stable within a couple of months, each
  deliberate budget move adds information from the week it runs, and directed exploration pulls ahead of random shifts
  within the first quarter.
\end{itemize}

\subsection{Next Steps}\label{next-steps}

We see two natural next steps. The first is to move from a single shock to time-varying curves. The market-shock case is
a first step into a moving market, in the form of a single mid-year jump, and extending the study to continuously
time-varying curves is the follow-up work we are doing next. On the model side, time-varying-coefficient MMMs,
as in \citealp{ng2021}, are the natural choice.

The second is to combine budget exploration with lift tests. A geo holdout or conversion lift experiment
\citep{vaver2011,gordon2019} probes a channel at a spend level that the history never visited, which is
the information the greedy loop does not collect. PyMC-Marketing supports \href{https://www.pymc-marketing.io/en/stable/notebooks/mmm/mmm_lift_test.html}{calibrating saturation curves directly with
lift test results}, and \citet{zhang2024}
describe the same calibration through ROAS priors. Exploration keeps the everyday data informative, and lift tests
anchor the points that matter most.

PyMC Labs develops PyMC-Marketing and works with marketing teams on this kind of measurement design.

\subsection{What the Policies Know}\label{what-the-policies-know}

A study that compares policies against the truth has to keep the truth out of their decisions, so every policy sees two
things only: the posterior of the model, re-fit on the weeks it has logged, and the plan that the optimizer derives from
that posterior. The exploration gate, the choice of donor and recipient channel, the choice of slice size, and the
whole-budget re-plans of aggressive Thompson all come from posterior draws alone. The directed score also divides by the
scale of the observation noise, which the model treats as known, so the policy knows what the model knows. The scores
rate each candidate at its raw weekly spend, and because the market responds to spend smoothed by carryover, a one-week
move is worth somewhat less than its score suggests, equally for every policy.

The true curves enter in two places, neither of them a decision: they generate the revenue that the loop observes each
week, and they define the oracle against which we measure the revenue every policy gives up. We fixed the step sizes and
the cadence in advance, as described in the \emph{Choosing the Settings} section, and never adjusted them against an outcome.

Three simplifications make the simulated world easier than a real one, and they apply to greedy and the explorers alike:

\begin{itemize}
\tightlist
\item
  \textbf{Per-channel observations:} the loop observes a noisy contribution per channel each week instead of one aggregate
  revenue line, so we set aside the attribution problem of a real MMM. The two-year aggregate fit at the start of the
  paper is the realistic case, and the \(94.5\%\) and \(5.5\%\) figures come from it.
\item
  \textbf{Known noise and carryover:} the observation noise and the carryover rate are known instead of estimated, and the
  fitted model has the same functional form as the market. Every failure in the loop is then a failure to identify the
  curves, never a failure to specify them.
\item
  \textbf{Constructed starting error:} we set how wrong the starting model is. In the stationary world it has a fixed offset
  from the truth, and in the hidden-gem world it has a confident, wrong belief about one channel. This construction
  makes the failure of greedy visible, and it is why the size of the hidden-gem result depends on our setup, as the
  remark in the \emph{A Misjudged Channel} section says.
\end{itemize}

\subsection{Reproducibility}\label{reproducibility}

All the code and data that reproduce this paper are available at \url{https://github.com/pymc-labs/mmm-loop}, and every
fleet-derived number and figure in it comes from one committed dataset and one command. The replication fleet is \(20\)
seeds times \(8\) policies times \(3\) worlds (stationary, hidden gem, market shock). We ran it through the packaged closed
loop with a full Bayesian re-fit every week at reduced sampler settings (nutpie NUTS, \(4\) chains, \(200\) tuning steps and
\(200\) draws per re-fit). The refit stream of each policy is seeded as \(1000(k+1) + 100000s\) for policy index \(k\) and
seed \(s\), and the observation-noise and exploration streams use \(53 + 1000s\) and \(65 + 1000s\).

The raw per-seed records ship with the repository, together with the code that reduces them to every number and figure
in this paper, and the repository README explains how to run it. The test suite of the repository checks the numbers
quoted in this text, including those of the two-year fit, against the committed records on every run.

Two companion notebooks, \texttt{adaptive\_budget\_simulation.ipynb} and \texttt{harder\_regimes.ipynb}, walk through the mechanism with
the same package. MCMC trajectories are sensitive to floating-point differences across platforms, so re-running the
fleet reproduces the qualitative results but not bit-exact records. The committed artifacts are the record.

Three measurement conventions apply throughout:

\begin{itemize}
\tightlist
\item
  \textbf{Paired comparisons:} every dollar difference against greedy, including the stationary \$178k premium, is a paired
  per-seed median. Within a seed, all eight policies share the market-noise stream, and policies with the same
  randomization pattern share their exploration weeks. As a result, ``N of 20 runs'' counts are paired comparisons on
  common random numbers, not independent replications.
\item
  \textbf{Oracle:} the oracle is the globally optimal constant split under the true curves, checked against the S-curve basin
  structure of the allocator.
\item
  \textbf{Uncertainty widths:} the uncertainty widths of the fleet are equal-tailed \(94\%\) intervals of the posterior
  half-saturation draws, normalized by the exact closed-form prior width. The widths in the \emph{Two Years of Data} section
  are \(94\%\) highest-density intervals, the convention of its plotting stack.
\end{itemize}

\subsection{Choosing a Policy}\label{choosing-a-policy}

No single policy wins everywhere, and the best choice depends on whether the main risk is a \emph{wrong model}, a \emph{moving
market}, or neither. \tblref{tbl-guide} turns our results into a starting recommendation.

For most teams, we suggest directed exploration as the default, because it buys the most reliable estimates per dollar
given up and is never far from the best earner. A faster reallocator (aggressive Thompson or optimistic UCB) is worth
the switch only if you expect abrupt shifts or have many channels. We do not recommend greedy alone: in a calm,
well-understood market it earns well and is nearly free, but it cannot tell you when the market has changed.

\begin{longtable}[]{@{}
  >{\raggedright\arraybackslash}p{(\linewidth - 4\tabcolsep) * \real{0.3402}}
  >{\raggedright\arraybackslash}p{(\linewidth - 4\tabcolsep) * \real{0.2577}}
  >{\raggedright\arraybackslash}p{(\linewidth - 4\tabcolsep) * \real{0.4021}}@{}}
\caption{A starting guide, not a rule. Match how aggressive a policy is to how fast you think the market moves, and keep some exploration on at all times, because you cannot know in advance which regime you are in. \label{tbl-guide}}\tabularnewline
\toprule\noalign{}
\begin{minipage}[b]{\linewidth}\raggedright
Situation
\end{minipage} & \begin{minipage}[b]{\linewidth}\raggedright
Recommended policy
\end{minipage} & \begin{minipage}[b]{\linewidth}\raggedright
Why
\end{minipage} \\
\midrule\noalign{}
\endfirsthead
\toprule\noalign{}
\begin{minipage}[b]{\linewidth}\raggedright
Situation
\end{minipage} & \begin{minipage}[b]{\linewidth}\raggedright
Recommended policy
\end{minipage} & \begin{minipage}[b]{\linewidth}\raggedright
Why
\end{minipage} \\
\midrule\noalign{}
\endhead
\bottomrule\noalign{}
\endlastfoot
Model already trusted, market stable & greedy, with a small always-on exploration floor & Cheapest allocation, but blind to anything it does not fund, so keep a little exploration on as an early warning \\
Need to defend the efficiency numbers behind the split & directed exploration & Most identification per point of revenue given up. Sharpens the next-dollar returns that a team has to defend \\
Suspect the model is wrong about an under-funded channel & directed or annealed directed & Aims the probe at what the model is least sure about, so it finds a mispriced channel fastest. Recovered \textasciitilde{}\(\$15\)M/yr in our gem regime \\
Can't compute per-channel uncertainty to aim at & eps-greedy (random shifts) & Low cost, and still beats greedy on learning, but less efficiently than aimed exploration \\
Market may shift abruptly (creative fatigue, competitive shock) & aggressive Thompson / optimistic UCB & Fastest reallocators. They move budget onto a channel as soon as it becomes valuable, which is what a sudden jump rewards \\
Many channels, diffuse priors, real upside to chase & optimistic UCB & The one policy that captured the weak tail in the twelve-channel sweep. Aimed uncertainty spreads too thin there \\
Revenue first, learning second & matched Thompson & Cheapest of the explorers, but learns the least, so only when a sharp model is not the deliverable \\
Measuring the learning ceiling & constant rotation (spread) & A benchmark for how fast the model \emph{could} learn. Not a production policy (gives up \textasciitilde{}\(17\%\) of revenue) \\
\end{longtable}

A marketing mix model used in a loop is only as good as the data the loop gives it, and a budget that maximizes this
quarter's revenue starves it of information. The fix is cheap: move a small slice of spend about one week in ten, and
aim those moves at what the model is least sure about.

In a calm market where the model is roughly right, this costs roughly a third of a revenue point a year and roughly
halves the model's uncertainty, which gives estimates a team can defend. In a market where the model is wrong, or one
that moves, the same small budget is how the loop finds revenue that greedy does not see, millions a year in our harder
regimes. We cannot know in advance which market we are in, which is why we recommend keeping a little aimed exploration
on at all times.

\section{Appendix: Learning on the Saturation Curve}\label{appendix-learning-on-the-saturation-curve}

\begin{figure}[H]
\centering
\includegraphics[width=0.88\textwidth]{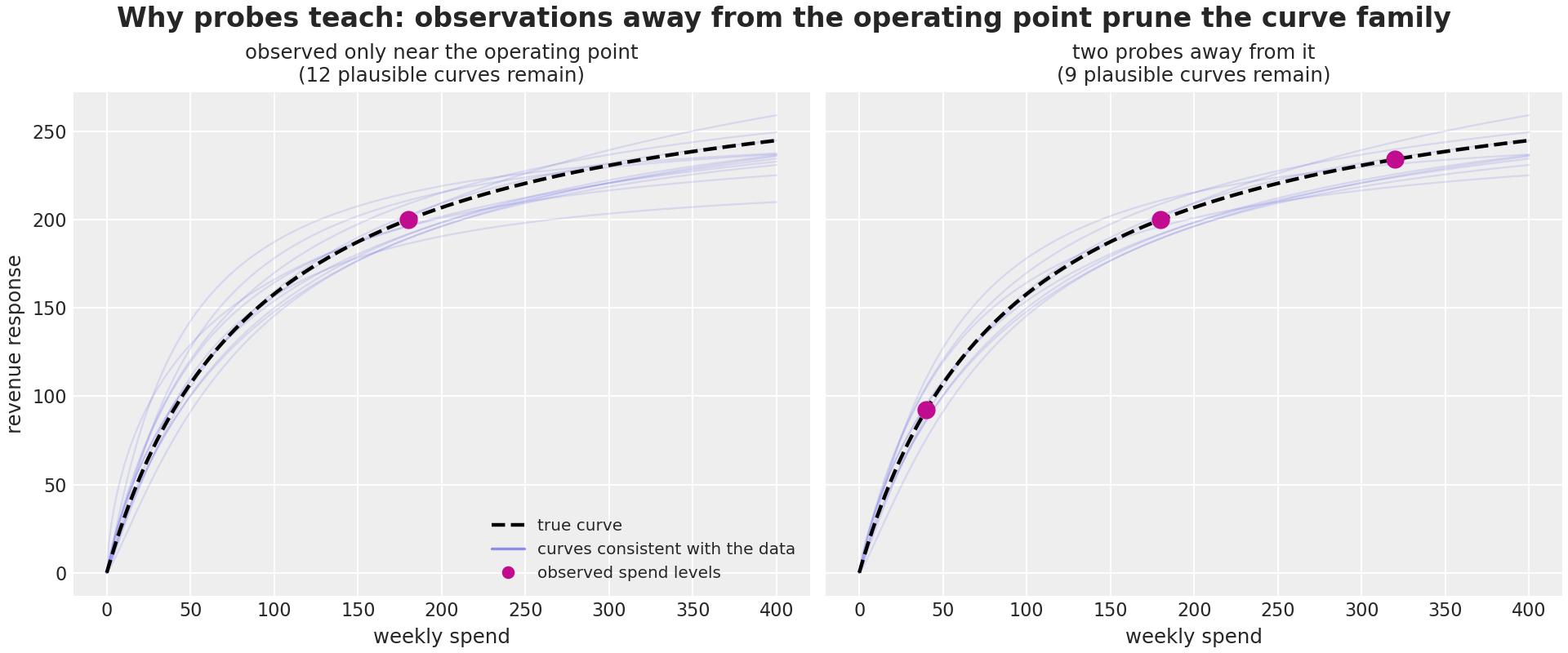}
\caption{Illustrative schematic, not simulation data. Left: curves consistent with observations at a single operating point,
where many shapes remain plausible. Right: two probes away from the operating point leave only curves near the
truth.}\label{fig-curve-probe}
\end{figure}

This appendix shows the central mechanism of the paper in two figures. Every channel has a saturating response curve,
and at any moment a policy operates the channel at one spend level on that curve. \figref{fig-curve-probe} draws the idea as a
schematic: many curves with different bends pass through a single well-observed operating point, so data collected only
there cannot separate them, while two probes away from the operating point rule out most of these curves and leave the
ones close to the truth. Exploration spends a little to move the operating point of a channel toward the spend levels
that separate these similar curves. This is what we mean by aiming a probe: we move spend toward the part of the curve
the model most needs to see, not at random.

\begin{figure}[H]
\centering
\includegraphics[width=0.92\textwidth]{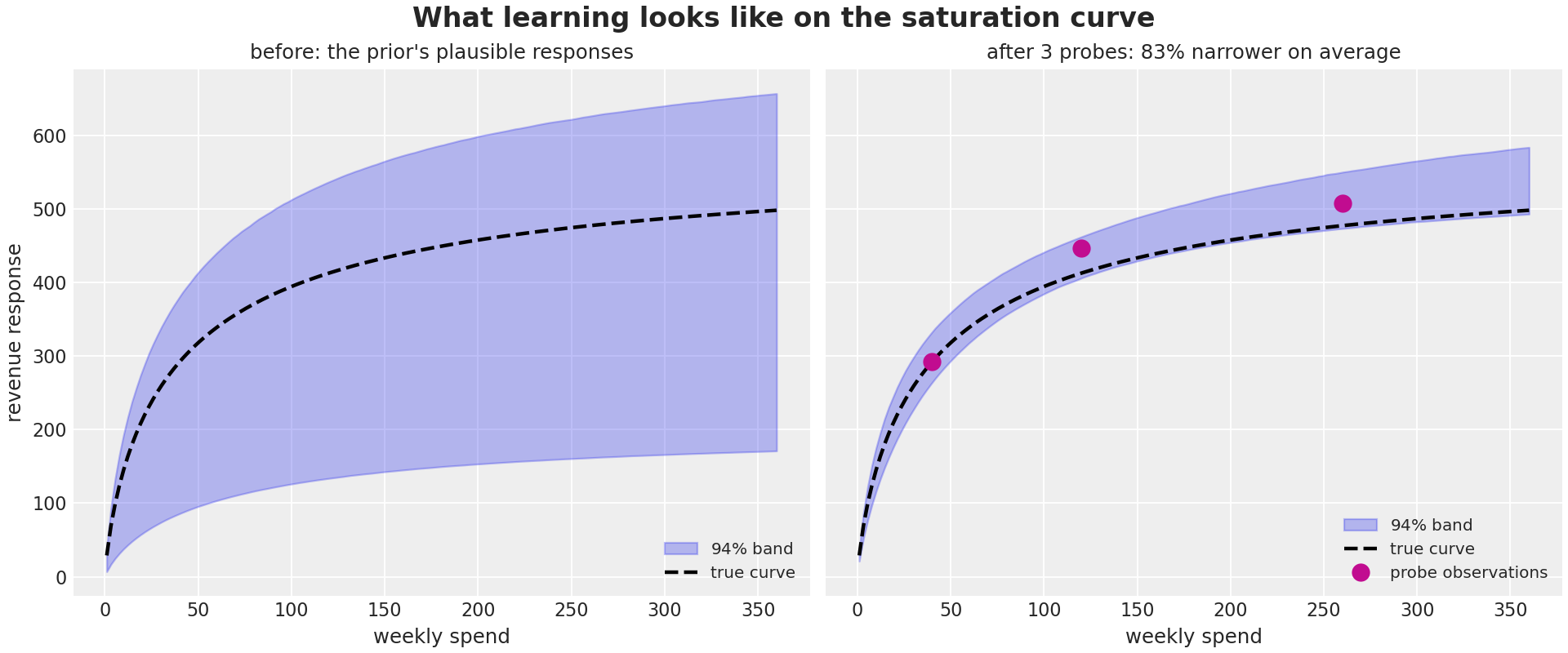}
\caption{Learning on the curve, from an exact grid posterior for a single illustrative channel. Left: the \(94\%\) band of the
prior around the response curve is wide. Right: after three probes across the spend range, the band narrows onto the
true curve, a reduction of roughly \(83\%\) in mean band
width.}\label{fig-learning-band}
\end{figure}

\figref{fig-learning-band} shows the same idea with real posterior output for a single channel, using an exact grid posterior
over the ceiling and the half-saturation of the channel. On the left, the starting belief leaves the response band wide,
so many curves with different bends are still plausible. On the right, three probe observations placed across the spend
range narrow the band onto the true curve and cut its mean width by about \(83\%\).

The amount of data does not explain the difference, because more identical weeks at one operating point would not have
narrowed the band. What narrows it is \emph{where} the new weeks are spent: the value of a week of data depends on where on
the curve it lands, and a revenue-optimal budget keeps landing in the one place that adds no new information.

\section{Appendix: Information Score}\label{appendix-information-score}

\begin{figure}[H]
\centering
\includegraphics[width=0.52\textwidth]{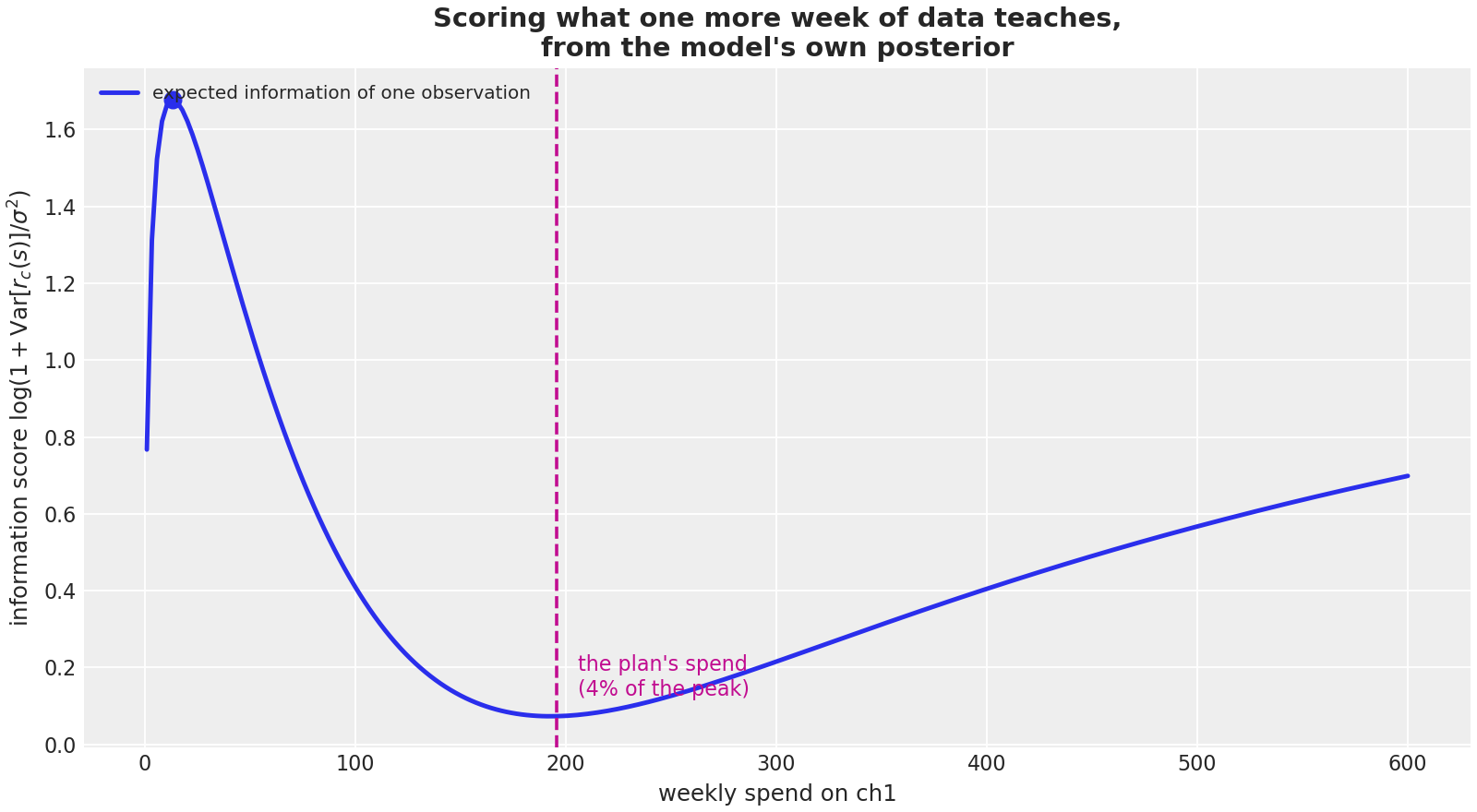}
\caption{Information score of one more week of data at each spend level, for the saturation of the flagship channel, computed
on the posterior of the loop after one quarter of the greedy plan. At the operating point of the plan (dashed line), the
score is a few percent of its peak, so one more week there adds almost nothing. The informative spend levels are the
ones the plan never visits.}\label{fig-informativeness}
\end{figure}

The main text says that a week of spend at the plan's own level teaches the model almost nothing, while a week spent
where the plausible curves disagree teaches the most. This appendix makes this precise, and \figref{fig-informativeness} maps
the idea for the flagship channel, using the posterior that the loop had after one quarter of the greedy plan.

Let \(s\) be a candidate spend level, let \(\mathrm{Var}[r_1(s)]\) be the posterior variance of the mean response of the
channel at that spend, and let \(\sigma\) be the scale of the weekly noise. We score the expected information of one more
observation at \(s\) by \(\log(1 + \mathrm{Var}[r_1(s)]/\sigma^2)\). For Gaussian quantities, this is the expected
information gain of the observation \citep{lindley1956,chaloner1995,rainforth2024}.

At the operating point of the plan, the score is a few percent of its peak: a quarter of data collected at that point
has already taught the model what it will see there, so one more such week adds almost nothing. In contrast, the score
rises steeply at the spend levels the plan never visits, where the plausible curves still disagree about the response,
and it peaks far from the operating point.

The reason is that history at one spend level tells the model the height of the curve at that point but not its shape,
and many different curves pass through that point. A new observation is valuable to the extent that it separates these
curves, and they disagree most where there are no data. That is the informative region, and a revenue-maximizing budget
never visits it.

\section{Appendix: Thompson Sampling and UCB}\label{app-thompson}

Readers who know Thompson sampling, the textbook method for earning while learning, with a field-tested record in
advertising \citep{schwartz2017}, will expect it to earn the most. Recall from the policy list, however, that the
aggressive variant re-plans the entire budget every week. This gives it far more freedom to move than the single
occasional slice of the other explorers, so its results mix how well it aims with how much it can move.

With all that freedom, aggressive Thompson finished as the worst earner of the model-guided policies, and it beat the
revenue of the random explorer in only \(1\) of \(20\) runs. The same freedom does give it sharp estimates, sharper than
eps-greedy, because re-planning the whole budget every week moves spend across the curves. This is the action-space
confound that the matched variant removes, by limiting the move to one small occasional slice.

The matched variant is therefore the fair test of the idea, because it differs from the other explorers only in what it
aims the same occasional move at. It was the best earner among the exploring policies: it gave up a median of about
\(0.17\) points of annual revenue against greedy and out-earned fixed directed exploration in \(15\) of \(20\) runs. However,
it ended the year with wider uncertainty than directed exploration in \(18\) of \(20\) runs, because moves aimed at revenue
go where they cost the least, which is also where they teach the least.

Directed exploration, the policy with the sharpest estimates among the policies a team would run, gave up only about a
third of a revenue point per year against greedy at the median. In this stationary market, sharper estimates cost real
sales during the learning year. Directed exploration does not avoid that cost, but it buys more information per point of
it.

One caveat applies to every ordering here. The starting beliefs in this market happen to be roughly right, which is the
situation where playing it safe pays. The \emph{A Misjudged Channel} section tests the opposite case, where the model starts
wrong and exploration earns revenue instead of costing it.

Optimistic exploration (UCB), the other textbook method, behaves in a similar way in this calm market where the model is
roughly right. It was among the cheapest exploring policies, giving up about a tenth of a revenue point more than
greedy, about the same as matched Thompson, and it ended sharper than greedy in \(16\) of \(20\) runs, but with a median
width still far above the aimed explorers (\tblref{tbl-uncert}).

The optimism of UCB spends its moves on the channels it \emph{hopes} are strong, which is close to what greedy already does,
so UCB earns at a low cost and learns little. UCB does better in the opposite setting: a diffuse market with many
channels and real upside to be optimistic about. The \emph{Boundary Conditions} section supports this, since UCB is the one
policy that captures the weak tail when the market has twelve channels.

\section{Appendix: Reusing the Exploration Log}\label{app-log}

Deliberate variation has one more benefit: the record it leaves. The history of a greedy loop can only tell how the one
plan it ran performed, whereas here every exploratory move is random with its probability recorded, which makes each one
a small randomized experiment. A randomized action with a known probability is also what makes an A/B test trustworthy,
and here these experiments accumulate at no extra cost from the exploration the loop already does.

With enough of them, the log can answer a causal question that past spend alone cannot: what would a different budget
rule have earned, without running it? We tested this on the log of the random explorer alone, scoring a rule that the
loop never ran: aim every exploratory move at the channel the data leave unfunded, at the same cadence of one week in
ten.

The behavior policy is the eps-greedy arm (\(20\) replications of \(52\) logged weeks, regenerated by \texttt{pixi\ run\ ope} with
the loop logging the selection probability of each move). We chose it because its randomization is fully stochastic,
with a known propensity at every step. The directed policies, in contrast, make conditional picks that are deterministic
given the posterior, which importance weighting cannot invert, and this is a design argument for keeping a stochastic
slice in production.

There are two ways to estimate what the unrun rule would have earned
\citep{bottou2013,dudik2011,li2011}. Plain inverse-propensity weighting
(IPS; \citealp{horvitz1952}) keeps only the logged weeks that happen to match the new rule and reweights them. It is
unbiased but highly variable here, because barely one week per re-run matches and \(10\) of the \(20\) replications contain
no matching week at all. It estimated a weekly value of \(750.4 \pm 60.3\) against a true \(775.2\).

The doubly robust (DR) estimator instead starts from the model the loop already carries, namely the prediction of the
rule's revenue from the logged decision-time posterior mean. It uses the importance weights only to correct the error of
that prediction, so it uses every week. It estimated \(776.4 \pm 9.0\), about \(6.7\) times steadier than IPS and off by
only \(0.2\%\) on the point estimate.

Two details of this demonstration matter. First, the scored quantity is the value of the rule for one week over the
contexts that the behavior policy logged, not what a year of running the rule would have accumulated. Second, the
headline reward series aligns each logged week with the steady-state target: it removes the carryover transient using
the curves of the simulator and then adds back the realized noise of the week. A production log would use the raw
observed revenue instead, and the raw-log variant, computed in the same file, lands within a tenth of a unit of the
headline numbers (\(750.5 \pm 62.6\) IPS, \(776.5 \pm 9.4\) DR).

The \(\pm\) figures in this appendix are spreads, the standard deviations across the \(20\) replications, not standard
errors of the mean. The companion notebook shows the full comparison and its figure, and \texttt{data/ope/ope\_numbers.json}
freezes the numbers, which the test suite checks. The log becomes more useful as it grows: it answers more what-if
budget questions, and its uncertainty is wider where the log is too thin to say.

\nocite{*}
\bibliographystyle{plainnat}
\bibliography{references}

\end{document}